# Anisotropic Growth of Gold Nanorods through Competition between Surface Adatom Migration and Crystalline Incorporation

*José Adriano da Silva*[a]

[a]Independent researcher, Taquarana, Alagoas, Brazil.

**ABSTRACT.** The anisotropic growth of gold nanorods (AuNRs) is commonly attributed to preferential Au deposition at their tips, arising from spatial differences in surfactant organization and precursor accessibility. Here, we propose an alternative mechanism in which growth anisotropy emerges from the competition between surface adatom migration and local crystalline incorporation, without requiring preferential initial deposition at the tip regions. On this basis, a mass-conserving kinetic framework, hereafter referred to as the *migration model*, is developed to establish a quantitative relationship between particle geometry, *effective surface diffusion length*, and the relative rates of longitudinal and transverse growth after symmetry breaking. Analysis of experimental growth trajectories under conventional ascorbic acid and hydroquinone-mediated synthesis conditions yields effective diffusion lengths of approximately 3.89 and 16.24 nm, respectively. Transferring the effective diffusion length obtained under conventional growth conditions to an independent experimental system reproduces the diameter evolution over the retrospectively selected interval of 16-120 min without parameter refitting (RMSE of 0.37 nm), using measured lengths and the initial diameter as input. Compared with the tested preferential tip deposition models with constant selectivity, with or without a constant fraction of tip-to-lateral migration, the migration model better describes the reference growth trajectories and captures an aspect-ratio maximum without imposing time-dependent deposition selectivity. The proposed framework also rationalizes the influence of reduction kinetics, solution acidity, and temperature on growth anisotropy in terms of the effective surface diffusion length. Collectively, these findings provide quantitative support for surface adatom migration as a mechanism capable of generating and regulating anisotropic AuNR growth, establishing a physically grounded framework for interpreting the relationship between interfacial kinetics and particle morphology.

# 1. INTRODUCTION

Gold nanorods (AuNRs) have attracted considerable attention because their anisotropic geometry gives rise to distinctive optical properties, particularly the presence of transverse and longitudinal localized surface plasmon resonances. The longitudinal plasmon resonance is highly sensitive to particle dimensions, aspect ratio (AR), and the surrounding dielectric environment, enabling substantial control over optical absorption and scattering across the visible and near-infrared spectral regions. These characteristics, together with advances in colloidal synthesis and surface functionalization, have established AuNRs as versatile building blocks for applications in sensing, photothermal conversion, imaging, and plasmonic nanostructures.[1] Among the available preparation strategies, seed-mediated synthesis in aqueous surfactant solutions has become particularly important because it enables the production of AuNRs in relatively high yields with controllable dimensions and ARs. Nevertheless, despite extensive experimental and theoretical investigations, a comprehensive molecular-level understanding of the processes responsible for their anisotropic growth remains elusive.[2]

In conventional seed-mediated synthesis, the formation of single-crystalline AuNRs involves the reduction of Au species onto preformed metallic seeds in a growth solution containing cetyltrimethylammonium bromide (CTAB), Ag ions, and a mild reducing agent, typically ascorbic acid (AA). One of the most widely discussed growth mechanisms attributes the preferential longitudinal growth of AuNRs to the formation of a relatively dense surfactant layer on their lateral facets, which restricts precursor access to these regions while favoring Au deposition at the less densely protected tips. Molecular dynamics simulations have provided support for this interpretation by demonstrating that surface curvature can influence the organization of adsorbed surfactant aggregates, the dimensions of interaggregate channels, and the free-energy barriers associated with the transport of Au-containing species toward the metallic surface.[3] Experimental evidence for anisotropic surfactant coverage has also been obtained by electron microscopy, with Murphy and co-workers reporting an approximately 30% lower CTAB density at the tips of AuNRs than along their lateral surfaces.[4] Although these observations indicate spatial differences in precursor accessibility arising from surfactant organization, they do not establish that preferential access to the tips is the dominant mechanism underlying anisotropic crystal growth. Indeed, the experimentally observed evolution of AuNR dimensions and morphology indicates that Au incorporation at lateral facets remains an important process throughout particle development.[5]

The limitations of attributing anisotropic growth predominantly to curvature-dependent surfactant coverage become particularly apparent when considering the synthesis of AuNRs with substantially different dimensions. Small AuNRs with diameters below 10 nm have been successfully prepared through both seed-mediated and seedless protocols, including particles exhibiting relatively high AR.[6,7] At such small diameters, the high transverse curvature of the lateral surface would be expected to hinder the formation of densely packed surfactant structures if curvature were the predominant determinant of interfacial organization. Consequently, the pronounced difference in precursor accessibility generally invoked to explain preferential longitudinal growth might be expected to become less effective as the particle diameter decreases. Nevertheless, these particles sustain substantial anisotropic growth despite their small transverse dimensions. Their existence therefore raises an important mechanistic question: whether differences in surfactant coverage and precursor accessibility are sufficient to account for anisotropic growth across the broad range of AuNR dimensions accessible experimentally, or whether additional processes occurring after Au species reach the metallic interface play a decisive role in determining the direction of crystal growth.

Further evidence motivating this distinction emerges from synthetic protocols employing binary surfactant mixtures and alternative reducing agents. In particular, the use of CTAB in combination with benzyldimethylhexadecylammonium chloride (BDAC), as well as the replacement of AA with hydroquinone (HQ), enables the formation of AuNRs with substantially higher AR than those typically obtained under conventional CTAB-AA conditions.[8,9] Moreover, pronounced longitudinal growth can occur in particles exhibiting relatively flat tip facets, for which the curvature-induced enhancement of precursor accessibility would be expected to be less pronounced than at rounded tips. Such observations challenge a direct and generally applicable relationship between tip surface curvature, surfactant packing density, and the extent of longitudinal growth. Furthermore, the sensitivity of AuNR AR to reduction kinetics suggests that the rate at which Au atoms are supplied to the metallic interface may influence their subsequent incorporation into the crystalline lattice. Collectively, these experimental findings motivate the investigation of mechanisms in which the direction of crystal growth is not predetermined exclusively by the location at which Au species initially reach the metallic surface, but instead emerges from the competition between interfacial transport and local crystalline incorporation.

Wu et al. investigated the ligand environment of AuNRs by solution NMR using MTAB, a thiolated analogue of CTAB selected for its suitability for NMR analysis. The authors reported similar trends in the headgroup chemical shifts of MTAB and CTAB upon molecular packing. Interestingly, neither chemical shift nor ligand density measurements revealed evidence of distinct ligand environments at the tips and lateral surfaces of AuNRs. These findings suggest that differences in surface curvature do not necessarily translate into differences in ligand packing density.[10]

In this work, we investigate an alternative growth mechanism for AuNRs in which anisotropic crystal growth arises from the redistribution of Au adatoms over the metallic surface following the initial symmetry-breaking stage. Rather than imposing a preferential deposition flux at the nanorod tips, we formulate a mass-conserving mathematical model based on the competition between surface diffusion, local crystalline incorporation, and the capture of migrating adatoms at the tip regions. Within this framework, preferential longitudinal growth emerges naturally from the geometry of the developing particle and the characteristic distance over which adatoms migrate before incorporation. The resulting formulation establishes a direct quantitative relationship between interfacial kinetics, particle dimensions, and the relative rates of longitudinal and transverse growth. Its predictive capabilities are evaluated against independent experimental growth trajectories and compared with alternative mechanisms based on preferential tip deposition with or without tip-to-lateral adatom migration. Particular emphasis is placed on the ability of the model to reproduce the evolving growth anisotropy and the spontaneous emergence of an AR maximum without imposing a time-dependent deposition selectivity. This approach provides a physically grounded and mathematically parsimonious framework for understanding anisotropic AuNR growth and interpreting the influence of synthetic conditions on the development of particle morphology.

## 2. THEORETICAL MODEL AND MATHEMATICAL FORMULATION

The proposed model describes the anisotropic growth of single-crystalline AuNRs after symmetry breaking and is based on five fundamental assumptions:

(i) Au is deposited on the lateral and tip surfaces with the same incident flux per unit area;

(ii) Au adatoms deposited on the lateral surfaces remain mobile for a finite period before crystalline incorporation;

(iii) Surface migration of mobile Au adatoms competes with local crystalline incorporation on the lateral surfaces. Adatoms that remain mobile can reach the terminal regions, whereas those incorporated locally contribute to transverse growth;

(iv) Under longitudinal growth conditions, the terminal regions act as efficient sinks for mobile Au adatoms. Adatoms deposited directly at the tips or reaching them by surface migration are assumed to undergo crystalline incorporation there, contributing to longitudinal growth;

(v) All deposited Au atoms are assumed to be incorporated into the crystalline lattice, either at the lateral facets or at the tip regions, with desorption and transient accumulation of mobile adatoms neglected under the quasi-steady-state approximation. Surface migration therefore redistributes the deposited Au without changing its total amount.

Assumptions (iii) and (iv) distinguish initial Au deposition from definitive crystalline incorporation. Wang and Palmer provided experimental evidence consistent with interfacet Au adatom migration,[11] while Katz-Boon et al. observed substantial surface atomic mobility in single-crystalline AuNRs.[12] More directly, Chen et al. observed preferential migration from lateral to terminal facets through vicinal facets in pentatwinned AuNRs by time-resolved high-resolution electron microscopy in vacuum.[13] Their solution-phase growth experiments and kinetic model further indicated that lower supersaturation favors interfacet migration over lateral incorporation, thereby promoting longitudinal growth. For single-crystalline AuNRs, Min et al. showed that the adsorption state of Br and Ag regulates the direction of anisotropic overgrowth. Their first-principles calculations indicate that adsorbate-dependent facet surface energies and Au adatom binding energies can favor redistribution toward terminal regions under longitudinal growth conditions.[14] Together, these studies support the physical basis of preferential terminal incorporation without establishing a uniform incident deposition flux or quantitatively demonstrating perfect terminal capture. Differences in local atomic coordination, facet structure, and the availability of step and kink sites can modify the barriers for incorporation and escape of mobile adatoms.[15] When terminal incorporation is much faster than escape back to the lateral surface, the tips can be approximated as perfectly absorbing boundaries. This limiting kinetic assumption does not require preferential precursor reduction at the tips. The relative terminal and lateral incorporation rates have not been independently determined under the growth conditions considered here. Estimates of surface diffusivities and characteristic mobile adatom lifetimes are provided in Section S1 of the Supporting Information.

Surface migration is represented by an effective axial diffusivity $D_s$, while local crystalline incorporation is described by a first-order rate constant $k$. The mean lifetime against local incorporation in the absence of terminal capture is $\tau = 1/k$. Let $L$ and $d$ denote the nanorod length and diameter, respectively, and $x$ the axial position measured from the nanorod center. Let $u(x)$ be the probability that an adatom initially at $x$ reaches either terminal region before local incorporation. For unbiased diffusion with a constant incorporation hazard, the backward equation[16] and absorbing boundary conditions are (see Section S2)

$$D_s \frac{d^2u}{dx^2} - ku = 0, \quad u(-L/2) = u(L/2) = 1$$

The characteristic decay length of this diffusion–incorporation equation is

$$l = \sqrt{D_s \tau} = \sqrt{\frac{D_s}{k}}$$

Unlike the root-mean-square displacement of unrestricted one-dimensional diffusion, this length is defined by the competition between diffusion and incorporation. For an exponentially distributed incorporation time with mean $\tau$ in the absence of boundaries, the root-mean-square displacement is $\sqrt{2}$ times $\ell$.

Solving the backward equation with the stated boundary conditions gives the terminal capture probability:

$$u(x) = \frac{cosh(x/l)}{cosh(L/2l)}$$

The spatial average over uniformly deposited lateral adatoms is

$$P = \frac{2l}{L} \, tanh(L/2l)$$

At fixed L, increasing the effective diffusion length increases the probability of terminal capture. Representative profiles of $u(x)$ are shown in Figure S10 of the Supporting Information. $P$ represents the average probability that Au adatoms deposited uniformly on the lateral surface reach either tip region before local crystalline incorporation. For a cylindrical nanorod, the lateral surface area is $A_l = \pi dL$ and the combined terminal area is $A_e = \pi d^2/2$. The corresponding incorporation rates are $JA_l(1 - P)$ and $J(A_e + A_lP)$, respectively, where $J$ is the incident Au atomic flux per unit area and $\Omega$ is the atomic volume of Au. The longitudinal, transverse, and volumetric growth rates are denoted by $v_L = \mathrm{d}L/\mathrm{d}t$, $v_d = \mathrm{d}d/\mathrm{d}t$, and $v_V = \mathrm{d}V/\mathrm{d}t$, respectively, where $V$ is the particle volume and $t$ is time. $R$ denotes the ratio of longitudinal to transverse growth rates.

$$v_d = 2\Omega J(1 - P)$$

$$v_L = 2\Omega J(1 + \frac{2L}{d}P)$$

$$V = \frac{\pi d^2 L}{4}; \quad v_V = \Omega J(\pi dL + \pi d^2/2)$$

$$R = \frac{v_L}{v_d} = \frac{1 + (2L/d)P}{1 - P}$$

Under the assumptions adopted in the proposed model, the above equations imply that surface adatom migration modifies the relative rates of longitudinal and transverse growth while conserving the total deposited mass. In the absence of migration, equal incident fluxes per unit area result in identical longitudinal and transverse growth rates. In the presence of migration, longitudinal growth is enhanced at the expense of transverse growth, with the magnitude of this enhancement governed by the migration probability and the lateral-to-end surface area ratio. For positive transverse growth, the aspect ratio $A = L/d$ increases when $R > A$ and decreases when $R < A$. The factor of two in the dimensional growth rates follows from the increase in diameter on both sides and in length at both ends. The effective diffusion length is inferred by fitting the coupled growth equations to reference dimensional trajectories or, when one measured dimension is used as input, by fitting the flux-independent geometric trajectory. The specific procedures are described in Sections 3.1, 3.2 and 3.4 and in Sections S2, S4 and S7 of the Supporting Information.

# 3. RESULTS AND DISCUSSION

## 3.1 Model Evaluation against the Experimental Data of Henkel et al.

The coupled differential equations for $L(t)$ and $d(t)$ in Section 2 were integrated starting at $t = 5$ min, when the particles already exhibited an anisotropic geometry, consistent with the scope of the proposed model. The initial symmetry-breaking stage involves distinct mechanistic processes, as discussed in our recently submitted Perspective,[17] whereas the present work focuses on the subsequent anisotropic growth of AuNRs. Henkel et al.[18] monitored AuNR growth using small-angle X-ray scattering (SAXS) and optical spectroscopy, describing the evolution of mean particle dimensions through the following exponential fits, with L and d in nm and t in min

$$L(t) = 3 + 40.2(1 - exp(-t/6))$$

$$d(t) = 3 + 10.92(1 - exp(-t/7.8))$$

These are continuous reference fits, not raw experimental points. As the available Au precursor is progressively consumed during nanorod growth, the incident Au deposition flux per unit area is expected to decrease with time. To account for this effect, an exponential decay of the incident flux is adopted as an effective kinetic assumption, while maintaining equal fluxes per unit area on the lateral and tip surfaces at any given time. This exponential dependence is not a consequence of the fundamental assumptions of the migration model, but an additional description of the temporal availability of Au at the metallic interface. Its parameters are determined by fitting the growth trajectories reported by Henkel et al.[18] rather than by direct experimental measurements of the deposition flux. The same exponential functional form is retained in calculations with and without surface adatom migration, allowing the contribution of migration to growth anisotropy to be evaluated separately from that of the temporal decay of the deposition flux. The incident flux is represented by

$$J(t) = J_5 \, exp[-\frac{t - 5}{T_J}], \quad B = 2\Omega J_5$$

where t is expressed in minutes, $J_5$ is the flux at the initial integration time, and $T_j$ is the characteristic flux decay time. B is the dimensional growth-rate scale at 5 min in the absence of redistribution. The factor of two is geometric. The coupled equations were integrated using SciPy solve_ivp (RK45, relative tolerance $10^{-10}$, absolute tolerance $10^{-11}$). The parameters $\ell$, B, and $T_j$ were jointly optimized by minimizing the sum of squared length and diameter residuals at 251 equally spaced times between 5 and 30 min, each residual being normalized by the corresponding reference growth increment over this interval (Section S2). Only the initial particle geometry is imposed, whereas the subsequent dimensions are calculated from the model. The fitted parameters are: $\ell = 3.887$ nm, $B = 1.033$ nm min$^{-1}$ and $T_j = 7.044$ min.

As shown in Figures 1a and Figure 1b, the proposed model simultaneously reproduces the longitudinal and transverse growth trajectories using a single set of kinetic parameters, yielding root-mean-square error (RMSE) values of 0.119 and 0.033 nm for length and diameter, respectively. As a sensitivity test, a constant fractional rate of change of the effective diffusion length was assumed, yielding the phenomenological expression

$$\ell(t) = \ell_5 \, exp[-\lambda(t - 5)]$$

This expression is not derived from the microscopic growth mechanism; it provides a simple positive, one-parameter extension of the constant-length approximation. The optimized values of $\ell_5 = 4.135$ nm and $\lambda = 0.01425$ min$^{-1}$ reduce the length and diameter RMSE values to 0.068 and 0.016 nm, respectively. The improved fit is consistent with a decrease in the effective diffusion length during growth, potentially reflecting changes in surface adatom diffusivity, mobile lifetime before crystalline incorporation, or both. It does not independently establish such a decrease. However, the available experimental data do not allow these contributions to be distinguished.

As shown in Figure 1c, the proposed model reproduces the emergence of a maximum in the AR while maintaining equal incident Au deposition fluxes per unit area on the lateral and tip surfaces throughout growth. The reconstructed experimental trajectory reaches a maximum AR of 3.270 at 9.90 min, whereas our *migration model* with a constant effective diffusion length predicts a maximum of 3.254 at 8.66 min. At 30 min, the reference velocity ratio is approximately 1.51, whereas the constant model gives 2.61. The discrepancy is important even though absolute late growth rates are small. A possible explanation for the deviations observed during the late stages of growth is the evolution of the crystallographic structure of the AuNR surface. Park et al.[19] reported the formation of high-index {250} lateral facets during the final stage of AuNR growth, and such structural changes could modify the energy barriers for surface adatom migration and the kinetics of local crystalline incorporation, potentially accounting for the late-stage deviations observed in Figure 1c. This interpretation is consistent with the improved agreement obtained when the effective diffusion length is allowed to decrease during growth.

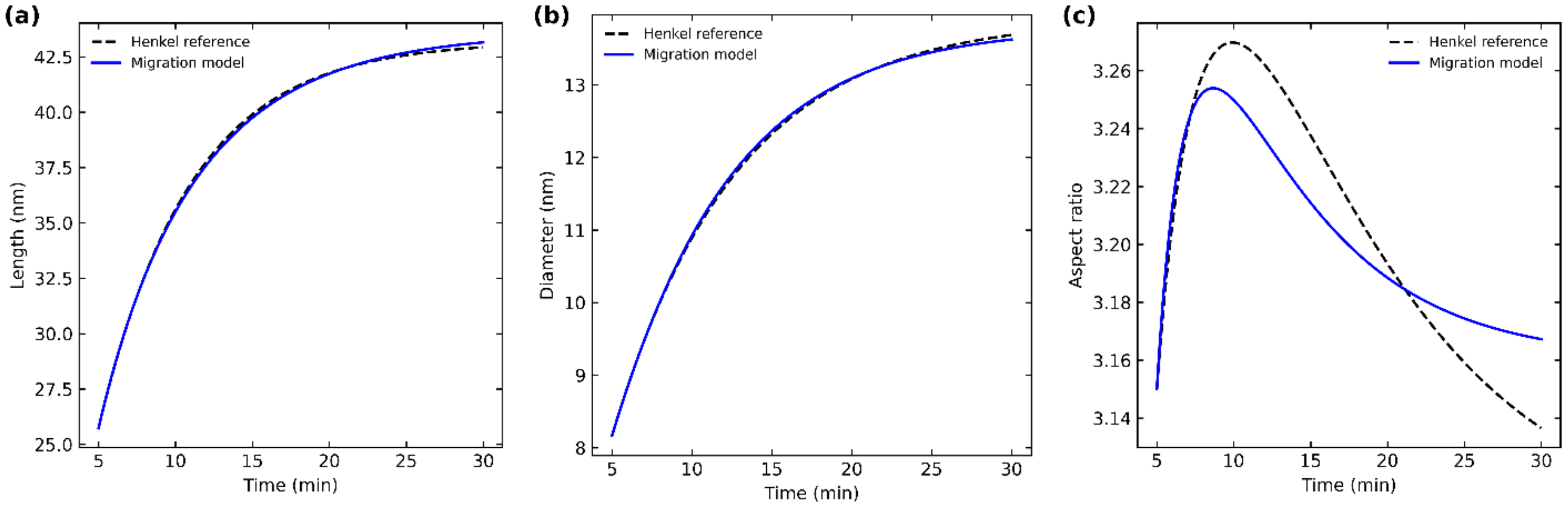

**Figure 1.** Comparison between the proposed *migration model* and the reconstructed experimental growth trajectories reported by Henkel et al.: (a) longitudinal growth, (b) transverse growth, and (c) AR evolution.

To assess whether the excellent agreement with the growth trajectories reported by Henkel et al.[18] arises from the proposed surface migration mechanism rather than from the flexibility of the kinetic fitting, an additional simulation was performed by suppressing surface adatom migration and reoptimizing the remaining kinetic parameters. As shown in Figure S1 and Table S2 of the Supporting Information, the absence of migration increases the longitudinal and transverse RMSE values by approximately 75- and 28-fold, respectively, and prevents the emergence of an AR maximum. These results demonstrate that the exponential supply law alone cannot account for the observed growth anisotropy under equal incident flux conditions, highlighting the physical relevance of lateral-to-tip adatom migration within the proposed framework.

## 3.2 Model Evaluation against the Experimental Data of Moreau et al.

Moreau et al. combined scanning transmission electron microscopy (STEM), X-ray fluorescence (XRF), and X-ray absorption fine structure (XAFS) to follow dimensional growth.[20] The reported STEM measurements provide mean particle dimensions at eight growth times between 8 and 120 min (Table S3 of the Supporting Information). From 8 to 12 min, mean length increases from 9.6 to 23.1 nm (140.6%), whereas mean width remains 6.3 nm at the reported precision. The authors associate axial growth with estimated surface Ag coverage and propose preferential Au deposition on Ag-poor regions. This interpretation is distinct from the migration hypothesis tested here.

Eliminating the common incident flux gives a conditional geometric trajectory, with measured length as the independent variable

$$\frac{\mathrm{d}d}{\mathrm{d}L} = \frac{1 - P}{1 + (2L/d)P}$$

A constant diffusion length fitted over 8-120 min gives 5.806 nm, with a diameter RMSE of 0.690 nm when the imposed initial point is included and 0.738 nm when it is excluded. The model overpredicts early transverse growth and underpredicts late growth. Starting at 12 or 16 min gives 4.426 or 3.970 nm, respectively. The latter differs from the Henkel et al.[18] value by only 2.1%. The predictive transferability of the proposed framework is illustrated in Figure 2. Using the effective diffusion length of 3.887 nm obtained independently from the Henkel et al.[18] growth trajectories, the model reproduces the diameter evolution reported by Moreau et al.[20] between 16 and 120 min without parameter refitting. The resulting RMSE is 0.373 nm (0.409 nm excluding the imposed initial point), with a predicted final diameter of 15.139 nm compared with the experimental value of 14.9 nm. The earlier start times give poorer transfer (Table S4 of the Supporting Information), and the 16 min window was selected retrospectively. Thus, the result demonstrates conditional cross-study consistency rather than a prospective prediction of the entire growth history. The experimental dimensions, sensitivity to the initial growth time, and calculated diameter trajectories are provided in Section S4 of the Supporting Information.

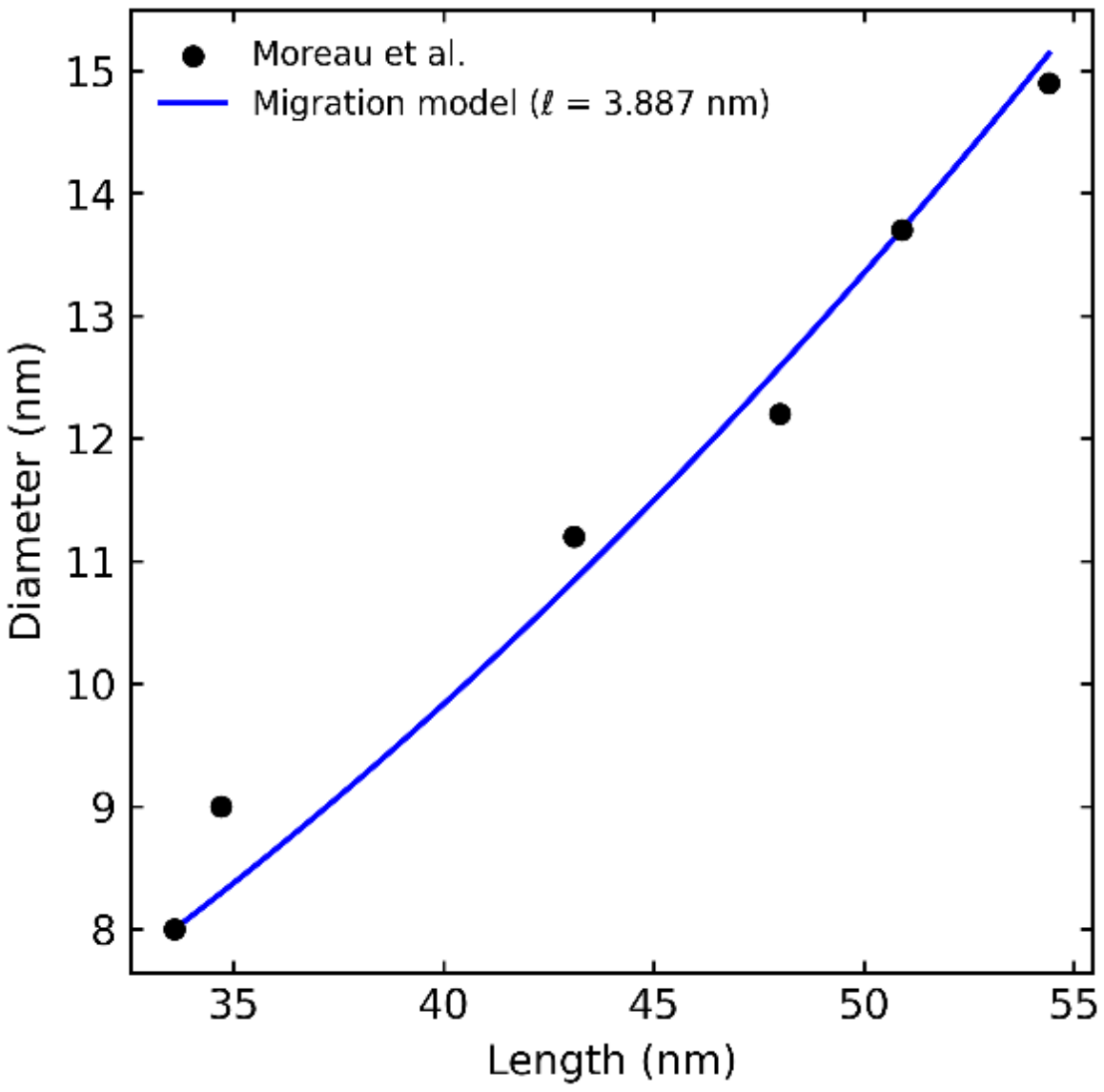

**Figure 2.** Comparison between the experimental dimensions reported by Moreau et al. and the predictions of the proposed surface adatom *migration model*, using the effective diffusion length of 3.887 nm previously determined from the growth trajectories of Henkel et al. The model predicts the diameter evolution from 16 to 120 min using the experimental lengths and initial geometry, without additional parameter fitting.

## 3.3 Influence of Growth Conditions on the Effective Surface Diffusion Length

The preceding analyses indicate that the effective surface diffusion length of Au adatoms, $\ell$, provides a common kinetic parameter for describing growth under different synthesis conditions. The question is therefore how changes in the reaction conditions can modify this length and, consequently, the partitioning of deposited Au between lateral and tip regions. The nature and concentration of the reducing agent, solution acidity and temperature can influence the reduction of Au species and hence the rate at which mobile Au adatoms are supplied to the growing particle. The incident deposition flux $J$, however, is not necessarily proportional to the overall solution-phase reduction rate. Moreover, since $J$ cancels out in the ratio between the longitudinal and transverse growth rates, accounting for the influence of deposition flux on growth anisotropy within the present model requires a kinetic relationship between $J$ and the characteristic lifetime of mobile adatoms, assuming constant surface diffusivity. As established in surface nucleation and crystal growth theories, a higher deposition flux can favor encounters between mobile adatoms and the formation of additional incorporation sites. Under the growth conditions considered here, such processes may shorten the characteristic mobile lifetime of Au adatoms before local crystalline incorporation.[15] To represent this possibility, we introduce a minimal phenomenological closure in which the effective first-order incorporation constant increases with the incident flux

$$k = k_0 + \alpha J; \quad \tau = \frac{1}{k_0 + \alpha J}$$

$$\ell(J) = \sqrt{\frac{D_s}{k_0 + \alpha J}}$$

Here, $k_0$ is the flux-independent contribution to incorporation and $\alpha$ describes the sensitivity of local capture to $J$. This closure is a hypothesis about effective kinetics rather than an elementary rate law. At fixed surface diffusivity, $D_s$, a decrease in $J$ increases the mobile lifetime $\tau$ and therefore $\ell$ when $\alpha > 0$. We define the relative flux j and the dimensionless fraction f of the reference incorporation rate attributable to flux-dependent processes

$$j = \frac{J}{J_5}, \quad f = \frac{\alpha J_5}{k_0 + \alpha J_5}$$

Here $J_5$ is the reference flux at 5 min. For nonnegative $k_0$ and $\alpha J_5$, f ranges from zero (entirely flux-independent incorporation) to unity (entirely flux-dependent incorporation). Normalizing the diffusion length by its reference value gives

$$l/l_5 = \frac{1}{\sqrt{1 - f + fj}}$$

For $f = 0$, the diffusion length is independent of flux, whereas for $f = 1$ it scales as $j^{-1/2}$. In the latter limit, a tenfold reduction in flux increases $\ell$ by a factor of approximately 3.16. At a given particle geometry, this increases the probability $P$ that an adatom deposited on a lateral surface reaches a tip region before local incorporation. Consequently, a larger fraction of the deposited Au contributes to longitudinal growth, even though the absolute migration rate need not increase. However, applying this kinetic relationship to the time-dependent deposition flux during the growth reported by Henkel et al.,[18] leads to progressively larger deviations from the reference trajectories as $f$ increases. This indicates that the influence of deposition flux on growth anisotropy across different synthesis conditions cannot be directly extrapolated to the temporal evolution of the effective surface diffusion length within a single growth process. Under the assumption of constant surface diffusivity, the flux-dependent kinetic relationship alone is insufficient to describe the Henkel et al. growth trajectories. Changes in surface structure and incorporation-site density may also contribute to its temporal evolution (Section S5, Table S6, and Figure S3 of the Supporting Information).

Figure 3 illustrates the morphological consequences of this kinetic coupling. Figure 3a presents the limiting flux-dependent relationship ($f = 1$), using the reference diffusion length of 3.887 nm obtained from the analysis of Henkel et al.,[18] with open circles indicating selected flux conditions rather than experimental measurements. The corresponding morphologies, shown in Figure 3b, were obtained by integrating the growth equations from identical initial geometries to a common final volume ($V = 2V_0$), revealing that lower fluxes favor particle elongation, whereas higher fluxes promote relatively greater transverse growth. These morphologies therefore represent conditional predictions of the model based on the assumed flux dependence of $\ell$, without individual fitting to experimental dimensions (Section S6 and Table S8 of the Supporting Information).

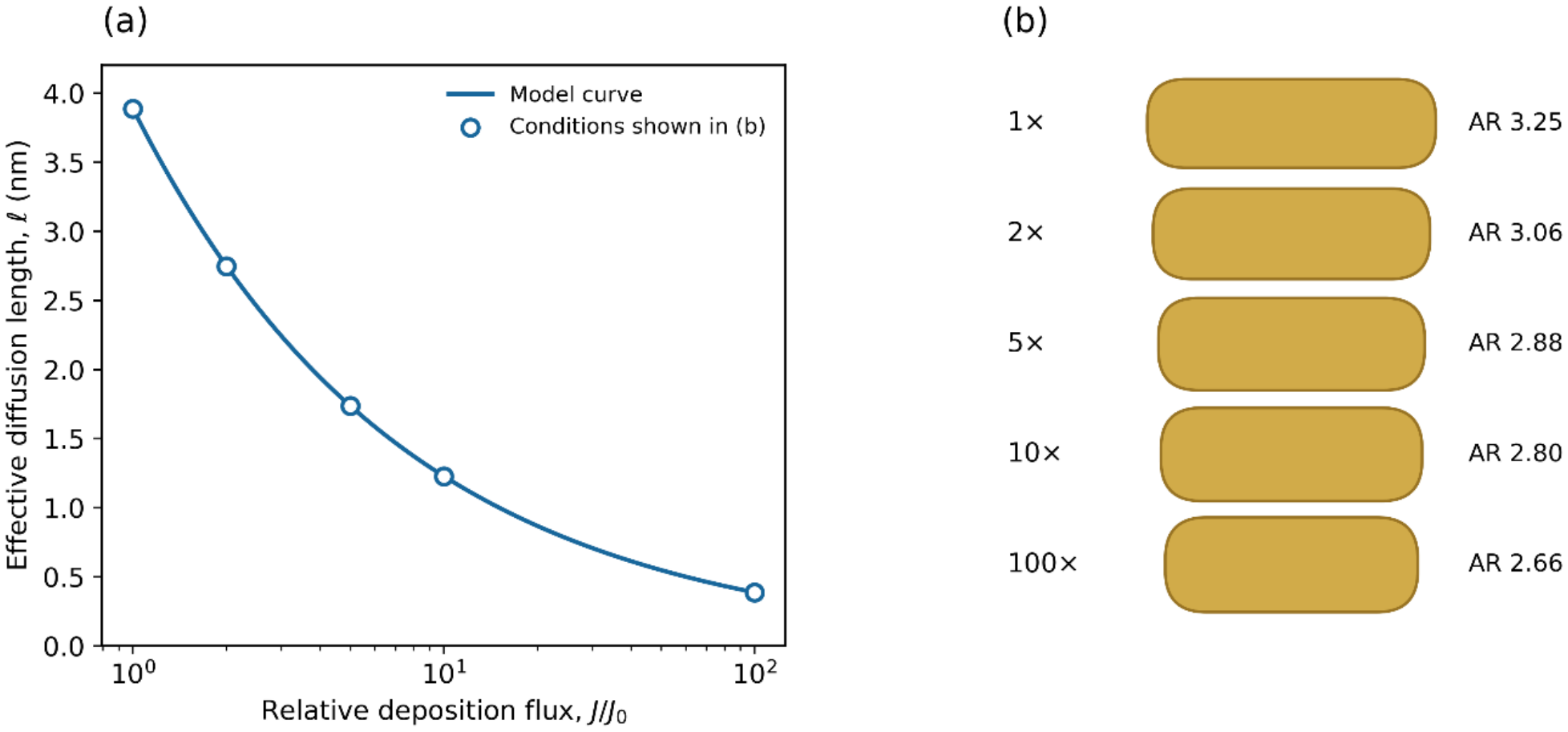

**Figure 3.** (a) Dependence of the effective surface diffusion length of Au adatoms on the relative Au deposition flux at constant surface diffusivity. The solid line represents the theoretical relationship, whereas the open circles indicate the selected flux conditions illustrated in panel (b). (b) Corresponding predicted nanorod morphologies and ARs at a fixed final particle volume ($V = 2V_0$). The multiplicative factors indicate the incident Au deposition flux per unit surface area relative to the reference flux ($J_5$) obtained from the analysis of the growth trajectories of Henkel et al. All morphologies correspond to identical amounts of incorporated Au and illustrate the influence of deposition flux on growth anisotropy rather than on absolute particle size under different synthesis conditions.

Experimental observations are consistent with the predicted influence of Au deposition kinetics on growth anisotropy, as illustrated by the results of Park et al.[19] who reported an approximately tenfold slower reduction rate with HQ than with AA, accompanied by spectroscopically estimated ARs of 7.7 and 4.1, respectively. Although the corresponding increase in AR of approximately 88% is qualitatively consistent with the model prediction of approximately 61% in the limiting constant-volume calculation (Table S7 of the Supporting Information), a direct quantitative comparison is not appropriate because the experimental reduction rate is not equivalent to an independently measured Au deposition flux. Furthermore, the morphologies illustrated in Figure 3b describe the partitioning of deposited Au between longitudinal and transverse growth for an identical amount of incorporated metal rather than predicting the absolute dimensions of AuNRs obtained under different synthesis conditions. In actual growth systems, differences in reducing agent concentration and precursor conversion can substantially affect the total amount of Au incorporated into each particle, allowing slower reduction kinetics to produce nanorods with both higher ARs and larger absolute dimensions, as may occur in HQ-mediated synthesis.

## 3.4 Model Evaluation against the Experimental Data of Vigderman and Zubarev

Vigderman and Zubarev monitored the growth of AuNRs under HQ-mediated synthesis conditions by measuring particle dimensions at different growth times using transmission electron microscopy (TEM).[9] The reported experimental data comprise six growth times between 3 and 12 h (Table S9 of the Supporting Information). The tip diameters exceed the waist diameter after 5 h (Figure S4 of the Supporting Information), indicating a departure from cylindrical geometry toward a dogbone-like morphology. The present model resolves only length and an effective diameter and therefore cannot predict the local development of enlarged tips. We use their arithmetic mean as the effective diameter and examine the use of the waist diameter alone in Section S7 of the Supporting Information. Eliminating the common deposition flux gives a geometric growth equation

$$\frac{dL}{dd} = \frac{1 + (2L/d)P}{1 - P}$$

Figure 4a compares the experimental evolution of nanorod length as a function of effective diameter with the model predictions obtained using the effective diffusion lengths associated with AA- and HQ-mediated growth conditions. By integrating the growth equation from the measured 3 h geometry using the effective diameter as the independent variable and minimizing the mean squared deviations between calculated and experimental lengths, an effective diffusion length of 16.238 nm is obtained, with a length RMSE of 4.930 nm (Section S7 and Table S10 of the Supporting Information). In contrast, the diffusion length of 3.887 nm obtained from the analysis of Henkel et al.[18] substantially underpredicts longitudinal growth, highlighting the sensitivity of growth anisotropy to the characteristic migration distance. Using the waist alone gives 17.439 nm, preserving the contrast. By using the experimental diameter as the independent variable, the model describes the relationship between longitudinal and transverse growth without requiring an explicit description of the time-dependent Au deposition flux. The corresponding evolution of the effective AR is presented in Figure 4b. Despite quantitative differences during the intermediate growth stages, the model captures the nonmonotonic evolution of growth anisotropy, including the emergence of an AR maximum followed by a progressive decrease. The dimensional increments between 9 and 11 h, however, yield a growth-rate ratio below unity, which cannot be reproduced under the equal incident flux assumption. The statistical significance of this local discrepancy cannot be established from the reported particle size distributions (Section S7 and Table S11 of the Supporting Information).

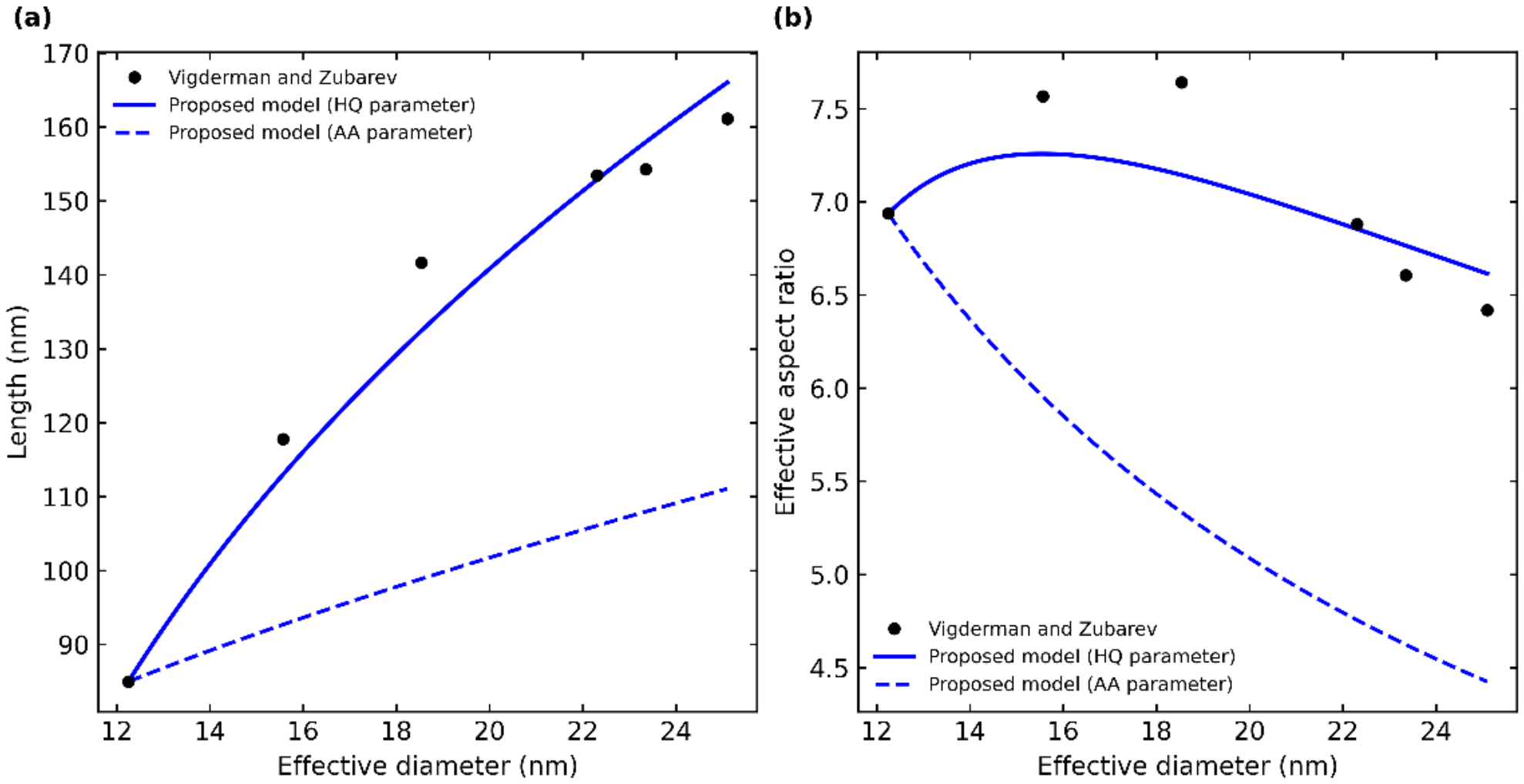

**Figure 4.** Comparison between the experimental data reported by Vigderman and Zubarev for HQ-mediated AuNR growth and the predictions of the proposed surface adatom *migration model*: (a) longitudinal growth and (b) effective AR evolution. Black symbols represent experimental values, whereas solid and dashed blue lines represent model predictions using the effective diffusion lengths of 16.238 and 3.887 nm associated with HQ-mediated and conventional AA-mediated growth conditions, respectively. The effective diameter is defined as the arithmetic mean of the waist and tip diameters.

The effective diffusion length obtained for HQ-mediated growth is approximately 4.18 times larger than that obtained under conventional AA-mediated growth conditions. Assuming the same effective surface diffusivity, this enhancement corresponds to a 17.45-fold increase in the characteristic mobile lifetime of Au adatoms, increasing their probability of reaching the tip regions before local crystalline incorporation at a given particle geometry. The same mathematical framework previously applied to conventional AA-mediated growth describes the main features of longitudinal growth and the nonmonotonic evolution of the AR reported by Vigderman and Zubarev by adjusting only the effective diffusion length, without requiring modifications to the governing equations or the introduction of additional kinetic parameters. The experimentally observed slower growth under HQ-mediated conditions is consistent with the weaker reducing ability of HQ compared with AA. Importantly, independent spectroscopic investigations by Amatori et al.[21] revealed remarkably similar N 1s and Br 3d photoelectron spectra for AuNRs synthesized using AA and HQ, suggesting that replacing the reducing agent does not substantially alter the CTAB layer arrangement. These experimental findings lend further support to the proposed kinetic interpretation, according to which the enhanced growth anisotropy observed under HQ-mediated conditions may arise from slower Au deposition favoring surface adatom migration relative to local crystalline incorporation, without necessarily requiring substantial structural changes in the adsorbed surfactant layer.

## 3.5 Influence of Acidity and Temperature on the Effective Surface Diffusion Length

The acid-dependent growth experiments of González-Rubio et al.[22] provide an additional quantitative assessment of the proposed model. The authors investigated the influence of acidity on AuNR morphology by varying the amount of added acid and determining the resulting mean lengths and diameters. To examine whether these morphological changes can be described by the *migration model*, the effective surface diffusion length required to reproduce the experimental morphology was initially determined for each acidity condition. The resulting values were described by the empirical power law

$$\ell(H) = C(H/80)^m$$

where H = [HCl]/[$HAuCl_4$] is the acid-to-Au molar ratio, C = 5.575 nm is the fitted diffusion length at H = 80, and m = 0.486 is the dimensionless fitted exponent. The parameters were obtained by least-squares regression in logarithmic space (Section S8 and Table S12). This relationship is empirical and does not establish a direct dependence of the deposition flux on acidity. Figure 5 compares the experimental dimensions and ARs with those obtained using this calibrated relationship and through a leave-one-out analysis, in which each acidity condition was successively excluded from the calibration and its final morphology reconstructed using the relationship established from the remaining conditions. This procedure assesses whether the inferred acidity dependence can describe growth anisotropy beyond the experimental conditions used in each calibration.

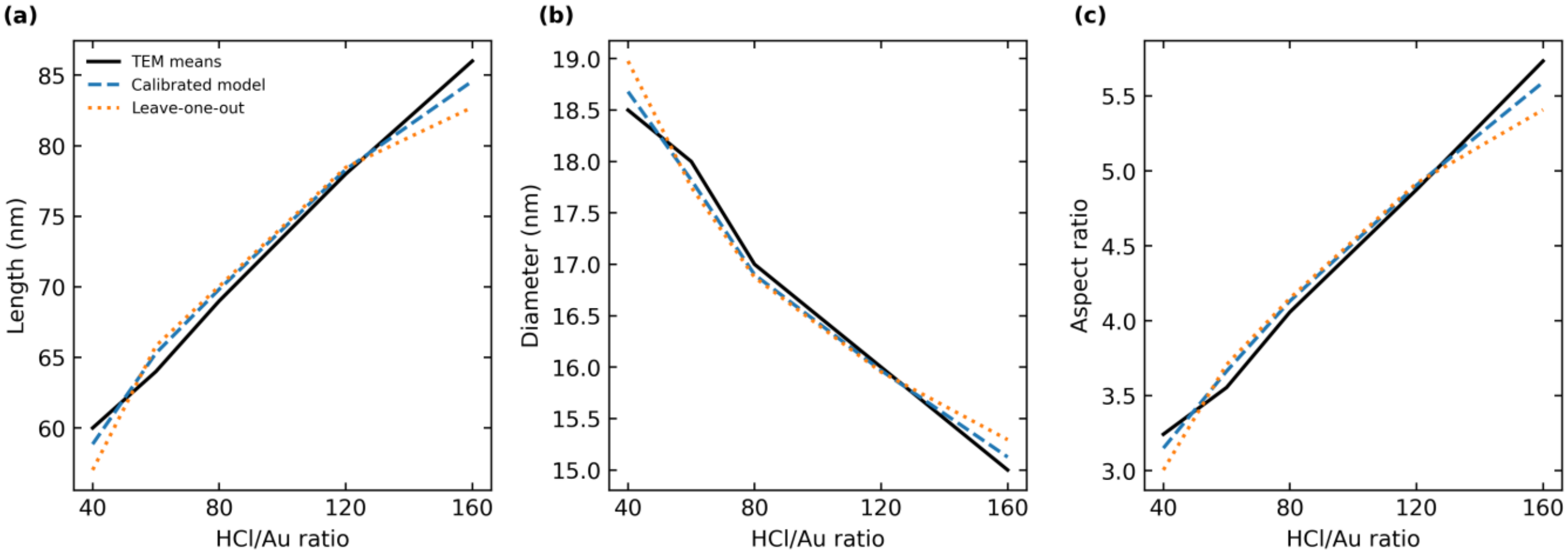

**Figure 5.** Dependence of (a) length, (b) diameter, and (c) AR on the acid-to-Au molar ratio. Lines connect discrete synthesis conditions rather than temporal growth trajectories.

Starting from a common assumed initial geometry, the growth equations were integrated to the final cylindrical volume calculated from the experimental mean dimensions. Thus, the total amount of incorporated Au is prescribed, whereas its partitioning between longitudinal and transverse growth is determined by the model. The full calibration yielded RMSE values of 1.08 nm for length, 0.14 nm for diameter, and 0.097 for AR (Section S8 and Table S12). The leave-one-out analysis tests the empirical acidity dependence at excluded conditions, conditional on their final volumes. These results are consistent with an acidity-dependent effective diffusion length but do not independently establish how acidity modifies the underlying interfacial kinetics.

Temperature provides a further means of modifying the competition between surface adatom migration and local crystalline incorporation. Liu et al.[23] reported a decrease in AR with increasing growth temperature, despite an increase in the overall particle dimensions. To examine this behavior, the effective surface diffusion length required to reproduce the measured morphology was inferred at each temperature using the *migration model*. Assuming Arrhenius dependences for surface diffusivity and local incorporation, the inferred lengths were described by a single thermal relationship (Figure 6a), yielding an apparent activation-energy difference of 0.804 eV between incorporation and diffusion. To assess the predictive capability of this relationship, each temperature was successively excluded from the calibration, including both measurements at 22 °C in the same exclusion, and the relationship established from the remaining temperatures was used to estimate the diffusion length at the excluded temperature. The growth equations were then integrated to the corresponding experimental final volume (Section S9 of the Supporting Information).

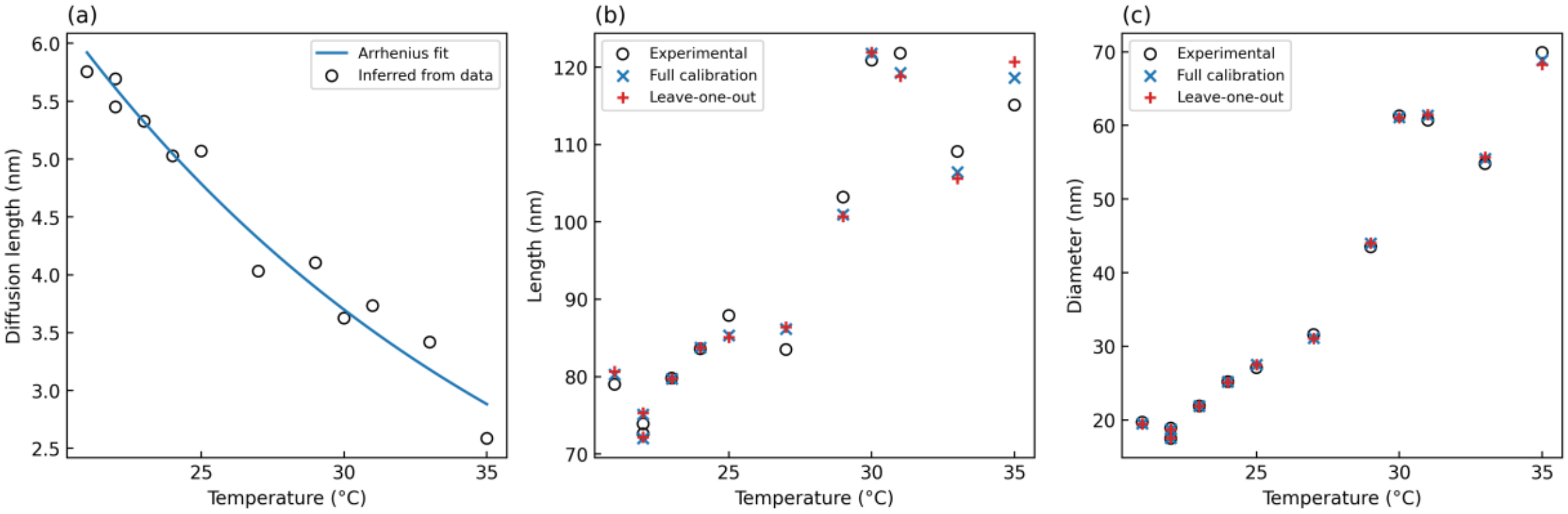

**Figure 6.** Temperature dependence of (a) the inferred effective surface diffusion length and its Arrhenius fit, (b) nanorod length, and (c) nanorod diameter. Open circles in (b) and (c) denote experimental mean dimensions reported by Liu et al. Crosses denote reconstruction using the full calibration, and plus signs denote leave-one-temperature-out predictions. All dimensional calculations use the corresponding experimental final cylindrical volumes.

The results in Figure 6 show that the thermal dependence of the effective surface diffusion length connects temperature to growth anisotropy within the *migration model*. The full calibration yielded RMSE values of 2.02 nm for length, 0.48 nm for diameter, and 0.081 for AR, compared with 2.60 nm, 0.64 nm, and 0.096, respectively, in the leave-one-temperature-out analysis (Section S9 and Table S13 of the Supporting Information). Thus, the relationship inferred from the remaining temperatures describes the partitioning of incorporated Au between longitudinal and transverse growth at the excluded temperature without fitting its anisotropy. The apparent activation-energy difference remains positive for alternative initial geometries of 6 × 4 nm and 15 × 6 nm (0.742 and 0.909 eV, respectively), consistent with a stronger temperature dependence of effective incorporation than of surface diffusivity within the adopted Arrhenius framework. Whereas Liu et al.[23] interpret the experimental trend through preferential tip deposition followed by tip-to-lateral migration, these results support its compatibility with lateral-to-tip migration competing with local crystalline incorporation, without independently establishing the microscopic mechanism or predicting the total incorporated Au.

## 3.6 Mechanistic Implications and Scope

Further experimental support for the proposed kinetic interpretation comes from the work of Burrows et al.,[24] who provided evidence for the direct reduction of Au(I) on Au surfaces and demonstrated that increasing the amount of seeds favored higher ARs, whereas increasing the amount of AA promoted a proportionally greater increase in width than in length. These observations are consistent with the proposed competition between surface adatom migration and local crystalline incorporation, although differences in the total amount of Au incorporated into the nanorods limit a direct quantitative comparison. The authors also proposed Ag-assisted reduction at the AuNRs tips, a complementary mechanism that can be accommodated by generalizing the *migration model* to allow a higher incident Au deposition flux at the tips than at the lateral surfaces. Under these conditions, longitudinal growth would be enhanced by both direct preferential tip deposition and the migration of Au adatoms from the lateral surfaces. In this context, it is noteworthy that the *migration model* satisfactorily describes the growth trajectories obtained with both AA and HQ, despite the substantially higher Ag concentrations employed in HQ-based syntheses.[9,19] Although greater Ag availability may favor its incorporation into the growing nanorods, the agreement obtained for both systems suggests that their morphological evolution can be described without explicitly accounting for Ag-mediated processes. This does not, however, preclude a mechanistic role for Ag, whose influence on surface adatom mobility and crystalline incorporation kinetics may be implicitly encompassed by the effective surface diffusion length.

The general mechanistic interpretation emerging from the experimental comparisons is summarized in Figure 7. As illustrated in Figure 7a, the proposed *migration model* distinguishes three successive processes involving Au deposition, surface adatom redistribution, and crystalline incorporation. In contrast to the conventional mechanism based on preferential Au deposition at the tips (Figure 7b), the *migration model* attributes growth anisotropy to the competition between surface adatom migration and local crystalline incorporation and this framework describes both rapid and slow growth conditions (Figure 7c).

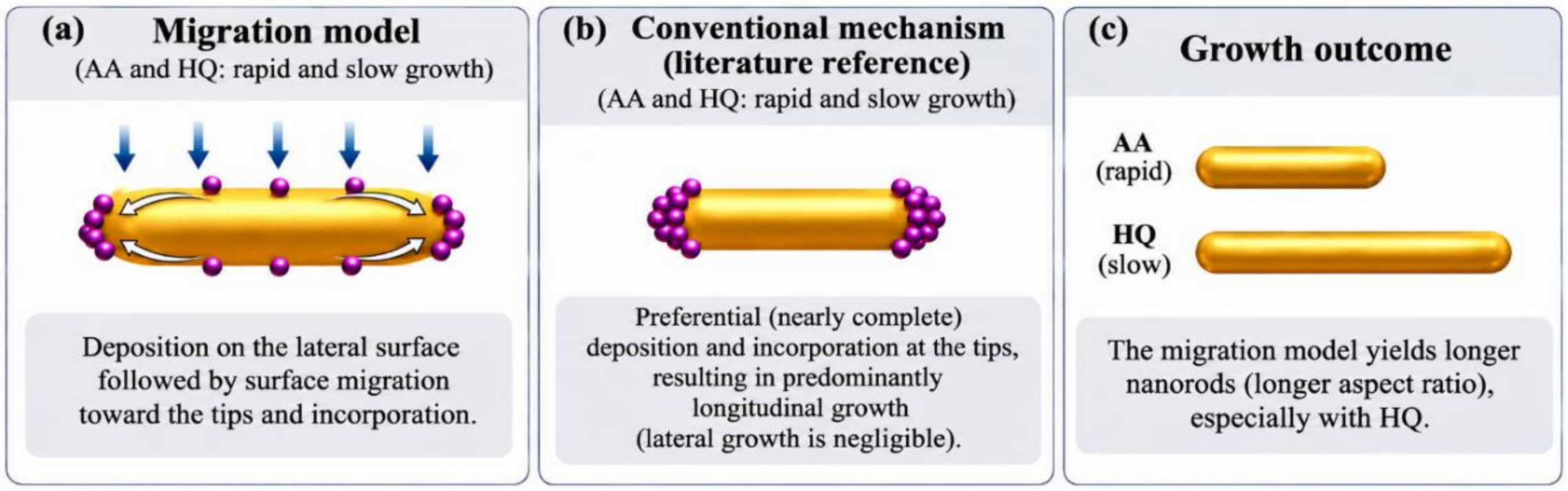

**Figure 7.** Schematic comparison between the proposed *migration model* and the conventional mechanism of anisotropic AuNR growth. (a) Proposed *migration model*, in which Au deposition is followed by competition between surface adatom migration toward the tips and local crystalline incorporation. (b) Conventional mechanism based on preferential Au deposition and incorporation at the tips. (c) Schematic illustration of the influence of growth kinetics within the *migration model*, illustrating how slower growth with HQ may favor longer adatom lifetimes and greater migration distances, resulting in higher AR compared with rapid growth with AA, assuming comparable surface diffusivities.

The ability of the migration model to describe anisotropic growth becomes particularly evident when compared with alternative growth mechanisms based on the conventional interpretation illustrated in Figure 7b. Two alternative models were mathematically evaluated, both assuming preferential Au deposition at the tips, either without interfacet adatom migration or with partial adatom migration from the tips toward the lateral surfaces (Section S10.1 of the Supporting Information). Optimization of the latter model against the growth trajectories of Henkel et al.[18] and Moreau et al.[20] yields a negligible fraction of tip-to-lateral adatom migration, effectively reducing it to the preferential tip deposition model without interfacet adatom migration (Table S14 and Figures S5 and S6 of the Supporting Information). For the growth trajectories reported by Vigderman and Zubarev,[9] the migration model also yields a lower diameter RMSE than either alternative, despite the additional adjustable parameter introduced by tip-to-lateral adatom migration (Table S14 and Figure S7 of the Supporting Information). Under equivalent fitting conditions, the migration model provides better agreement with the dimensional evolution and more accurately describes the temporal evolution of growth anisotropy. For the reconstructed growth trajectories of Henkel et al.,[18] the mean absolute percentage error of the longitudinal-to-transverse growth-rate ratio, defined as the ratio of the rate of increase in nanorod length ($\mathrm{d}L/\mathrm{d}t$) to that in diameter ($\mathrm{d}d/\mathrm{d}t$), is reduced by approximately 49% relative to the preferential tip deposition model without interfacet adatom migration (Section S10.2, Table S15, and Figures S8 and S9 of the Supporting Information).

To further evaluate the mechanistic implications of preferential Au deposition at the tips, we considered the limiting case in which direct Au deposition on the lateral surfaces is completely suppressed, as proposed by the conventional CTAB bilayer model (the classical *zipping* mechanism). As discussed in our previous work, a continuous CTAB bilayer would constitute an energetic barrier to the transport of charged $[AuBr_2]^-$ species toward the lateral surfaces of growing AuNRs.[25] Under this assumption, all Au incorporated into the lateral surfaces must originate from adatoms initially deposited at the tips. By applying mass conservation to the reconstructed dimensional evolution reported by Henkel et al.,[18] we estimated the fraction of the total deposited Au that must be incorporated into the lateral surfaces during the investigated growth interval. The cumulative fraction b was calculated as the lateral volume increment divided by the total volume increment over the 5-30 min interval, yielding b = 0.686948 (68.7%). Under exclusive tip deposition, this fraction represents Au initially deposited at the tips and subsequently incorporated laterally. It is a cumulative fraction inferred from the reference trajectories, not a directly measured migration probability. The following test assumes that this fraction remains constant (Section S10.3). As shown in Figure 8, although the resulting growth model satisfies the overall mass redistribution required to account for the observed transverse growth, it fails to reproduce the intermediate maximum in the AR evolution, in marked contrast to the excellent agreement achieved by the proposed migration model.

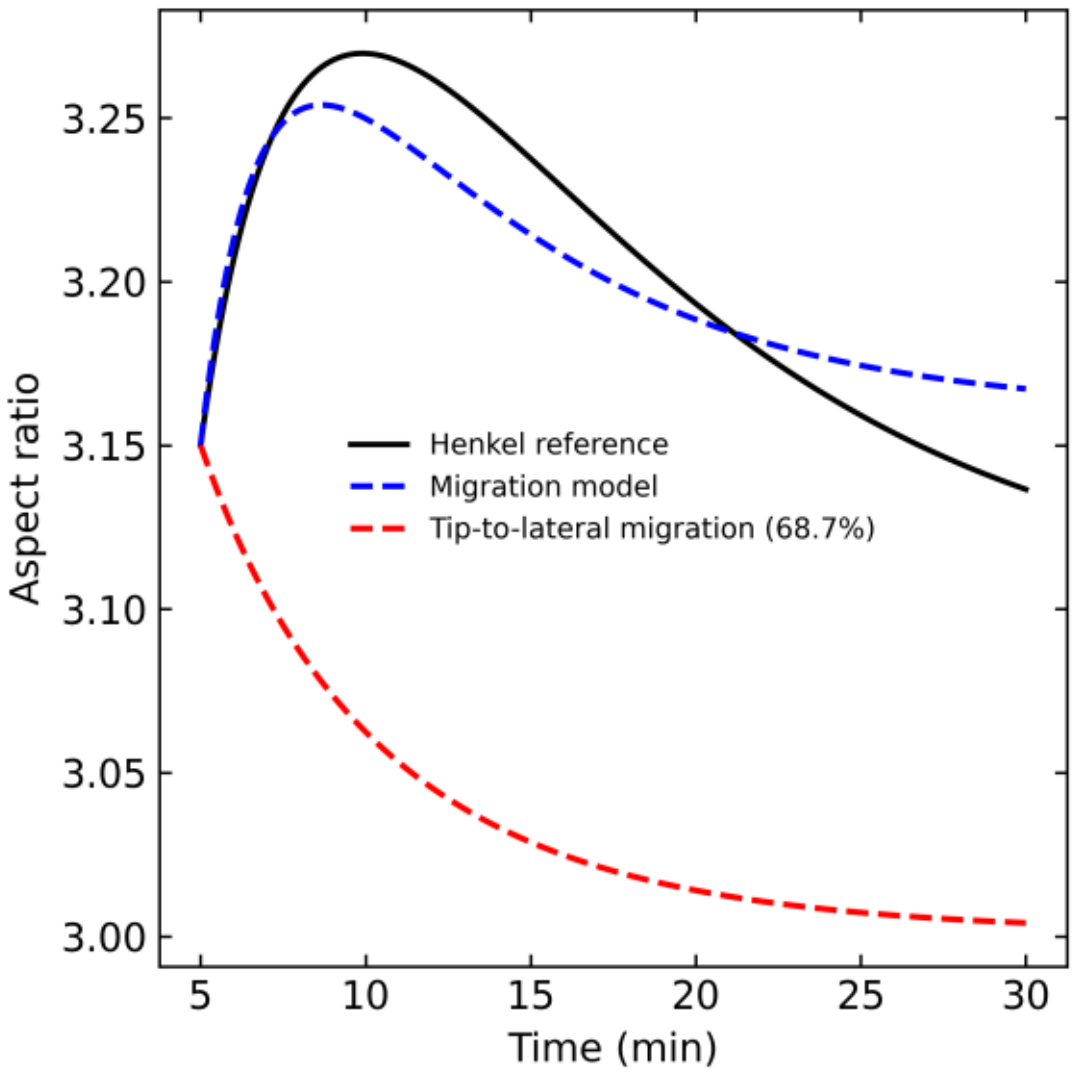

**Figure 8.** AR evolution reconstructed from Henkel et al. and calculated using the proposed lateral-to-tip *migration model* and the limiting case of exclusive terminal deposition followed by tip-to-lateral migration with a constant fraction of 68.7%.

The exclusive terminal deposition model yields an RMSE of 0.175 for the AR evolution reconstructed from Henkel et al., compared with 0.018 for the proposed migration model. For exclusive terminal deposition with a constant fraction b transferred to the lateral surface, the longitudinal and transverse growth rates follow from the terminal and lateral volume balances, respectively

$$v_L = 2\Omega J_e(1 - b), \quad v_d = 2\Omega J_e \frac{bd}{2L}$$

Here $J_e$ is the incident atomic flux per unit terminal area. Dividing the transverse rate by the longitudinal rate eliminates the common supply term

$$\frac{dd}{dL} = \frac{b}{2(1 - b)} \frac{d}{L}$$

Separating variables and integrating from the initial geometry ($L_0$, $d_0$) gives

$$ln(\frac{d}{d_0}) = \frac{b}{2(1 - b)} \, ln(\frac{L}{L_0})$$

Using $A = L/d$ and $A_0 = L_0/d_0$ yields the geometric relationship

$$A = A_0 \left(\frac{L}{L_0}\right)^{\frac{2-3b}{2(1-b)}}$$

For any constant $b$ with $0 \leq b < 1$ and positive longitudinal growth, the AR varies monotonically with increasing length or remains constant at $b = 2/3$. At $b = 0.686948$, the AR decreases monotonically and cannot reproduce the intermediate maximum of the reference trajectory. This structural limitation, independent of the assumed temporal Au supply law, challenges the interpretation of anisotropic AuNR growth based on complete suppression of lateral Au deposition combined with a constant fraction of tip-to-lateral adatom migration.

The experimental and theoretical evidence discussed in Section 2 supports the distinction between initial Au deposition and crystalline incorporation.[13] These findings favor a mechanism involving direct Au deposition on the lateral surfaces, consistent with the presence of accessible channels between adsorbed CTAB aggregates, as previously proposed. Further experimental investigations of adatom lifetimes, surface diffusivity, and deposition fluxes would enable independent assessment of the proposed mechanism.

## 4. CONCLUSIONS

In this work, we proposed a mechanistic framework for the anisotropic growth of single-crystalline AuNRs based on the competition between surface adatom migration and local crystalline incorporation. The migration model demonstrates that preferential longitudinal growth can emerge naturally from the redistribution of Au adatoms toward the tip regions, without requiring preferential initial deposition at the tips. The mathematical formulation establishes a direct relationship between particle geometry, effective surface diffusion length, and growth anisotropy. Compared with the tested constant-selectivity preferential tip deposition models, with or without a constant fraction of tip-to-lateral migration, the migration model provides better agreement with the reference growth trajectories and reproduces an AR maximum. Conditional transfer of the effective diffusion length between independent experimental systems supports its usefulness beyond individual trajectory fits, although the successful transfer window was selected retrospectively.

The proposed framework provides a conditional interpretation of the effects of reduction kinetics, solution acidity, and temperature on growth anisotropy, while allowing for possible Ag-mediated contributions to the effective surface kinetics. The acidity and temperature analyses use measured final volumes and empirical calibrations rather than independently predicting total Au incorporation. Although the individual contributions of surface diffusivity and adatom lifetime cannot be independently resolved from the available growth data, their combined effect provides a consistent description of growth anisotropy under different synthetic conditions. By distinguishing the location of initial Au deposition from that of its definitive crystalline incorporation, this work establishes a complementary perspective on the origin and regulation of anisotropic growth after symmetry breaking. These findings provide a physical basis for the rational design of synthetic protocols through the control of interfacial transport and incorporation kinetics, with potential applicability to other anisotropic metallic nanostructures.

## SUPPORTING INFORMATION

The Supporting Information provides a discussion of the microscopic plausibility of surface adatom migration (Section S1), the detailed mathematical derivation and numerical procedures of the migration model (Section S2), an evaluation of the contribution of surface adatom migration to growth anisotropy (Section S3), and an assessment of the transferability of the effective surface diffusion length using the experimental data of Moreau et al. (Section S4). Additional analyses address the sensitivity of growth anisotropy to flux-dependent crystalline incorporation (Section S5), predicted nanorod morphologies under different Au deposition fluxes (Section S6), and the determination of the effective surface diffusion length for HQ-mediated growth (Section S7). The effects of acidity and temperature on the effective surface diffusion length are examined in Sections S8 and S9, respectively. Finally, Section S10 presents a quantitative comparison with alternative growth mechanisms, including geometric growth trajectories (Section S10.1), the temporal evolution of growth anisotropy (Section S10.2), and the limiting case of exclusive tip deposition (Section S10.3).

## AUTHOR INFORMATION

**Corresponding Author**

*E-mail: jose.adriano.ds@gmail.com

ORCID

José Adriano da Silva: 0000-0003-3988-7924

## REFERENCES

(1) Zheng, J. P.; Cheng, X. Z.; Zhang, H.; Bai, X. P.; Ai, R. Q.; Shao, L.; Wang, J. F.; Gold Nanorods: The Most Versatile Plasmonic Nanoparticles *Chem. Rev.* **2021**, *121* (21), 13342-13453. https://doi.org/10.1021/acs.chemrev.1c00422.

(2) da Silva, J. A.; Netz, P. A.; Meneghetti, M. R.; Applying Molecular Dynamics Simulations to Unveil the Anisotropic Growth Mechanism of Gold Nanorods: Advances and Perspectives *J. Chem. Inf. Model.* **2025**, *65* (6), 2730-2740. https://doi.org/10.1021/acs.jcim.4c02009.

(3) da Silva, J. A.; Netz, P. A.; Meneghetti, M. R.; Growth Mechanism of Gold Nanorods: the Effect of Tip-Surface Curvature As Revealed by Molecular Dynamics Simulations *Langmuir* **2020**, *36* (1), 257-263. https://doi.org/10.1021/acs.langmuir.9b03235.

(4) Janicek, B. E.; Hinman, J. G.; Hinman, J. J.; Bae, S. H.; Wu, M.; Turner, J.; Chang, H.-H.; Park, E.; Lawless, R.; Suslick, K. S.; Murphy, C. J.; Huang, P. Y. Quantitative Imaging of Organic Ligand Density on Anisotropic Inorganic Nanocrystals. *Nano Lett.* **2019**, 19 (9), 6308-6314. https://doi.org/10.1021/acs.nanolett.9b02434.

(5) Park, K.; Drummy, L. F.; Wadams, R. C.; Koerner, H.; Nepal, D.; Fabris, L.; Vaia, R. A.; Growth Mechanism of Gold Nanorods *Chem. Mater.* **2013**, *25* (4), 555-563. https://pubs.acs.org/doi/10.1021/cm303659q.

(6) Chang, H.-H.; Murphy, C. J. Mini Gold Nanorods with Tunable Plasmonic Peaks beyond 1000 nm. *Chem. Mater.* **2018**, 30 (4), 1427-1435. https://doi.org/10.1021/acs.chemmater.7b05310.

(7) Jana, N. R. Gram-Scale Synthesis of Soluble, Near-Monodisperse Gold Nanorods and Other Anisotropic Nanoparticles. *Small* **2005**, 1 (8-9), 875-882. https://doi.org/10.1002/smll.200500014.

(8) Wadams, R. C.; Fabris, L.; Vaia, R. A.; Park, K. Time-Dependent Susceptibility of the Growth of Gold Nanorods to the Addition of a Cosurfactant. *Chem. Mater.* **2013**, 25 (23), 4772-4780. https://doi.org/10.1021/cm402863h.

(9) Vigderman, L.; Zubarev, E. R. High-Yield Synthesis of Gold Nanorods with Longitudinal SPR Peak Greater than 1200 nm Using Hydroquinone as a Reducing Agent. *Chem. Mater.* **2013**, 25 (8), 1450-1457. https://doi.org/10.1021/cm303661d.

(10) Wu, M.; Vartanian, A. M.; Chong, G.; Pandiakumar, A. K.; Hamers, R. J.; Hernandez, R.; Murphy, C. J. Solution NMR Analysis of Ligand Environment in Quaternary Ammonium-Terminated Self-Assembled Monolayers on Gold Nanoparticles: The Effect of Surface Curvature and Ligand Structure. *J. Am. Chem. Soc.* **2019**, 141, 4316-4327. https://doi.org/10.1021/jacs.8b11445.

(11) Wang, Z. W.; Palmer, R. E. Mass Spectrometry and Dynamics of Gold Adatoms Observed on the Surface of Size-Selected Au Nanoclusters. *Nano Lett.* **2012**, 12 (1), 91-95. https://doi.org/10.1021/nl2037112.

(12) Katz-Boon, H.; Walsh, M.; Dwyer, C.; Mulvaney, P.; Funston, A. M.; Etheridge, J. Stability of Crystal Facets in Gold Nanorods. *Nano Lett.* **2015**, 15 (3), 1635-1641. https://doi.org/10.1021/acs.nanolett.5b00124.

(13) Chen, P. Z.; Skirzynska, A.; Yuan, T.; Voznyy, O.; Gu, F. X. Asymmetric Interfacet Adatom Migration as a Mode of Anisotropic Nanocrystal Growth. *J. Am. Chem. Soc.* **2022**, 144, 19417-19429. https://doi.org/10.1021/jacs.2c07423.

(14) Min, Y.; Kim, E. M.; Yoon, S.; Zhang, S.; Fichthorn, K. A.; Kim, M. J. Adsorption Kinetics of $Br^-$ and $Ag^+$ Governing $CTA^+$-Directed Anisotropic Overgrowth of Au Nanorods. *Chem. Mater.* **2026**. https://doi.org/10.1021/acs.chemmater.6c02415.

(15) Rost, M. J.; Jacobse, L.; Koper, M. T. M. The Dualism between Adatom- and Vacancy-Based Single Crystal Growth Models. Nat. Commun. 2019, 10, 5233. https://doi.org/10.1038/s41467-019-13188-0.

(16) Redner, S. A Guide to First-Passage Processes; Cambridge University Press: Cambridge, 2001. https://doi.org/10.1017/CBO9780511606014.

(17) da Silva, J. A.; Netz, P. A.; Meneghetti, M. R. Understanding of Symmetry Breaking in Single-Crystal Gold Nanorod Growth. *Langmuir* submitted for publication, 2026.

(18) Henkel, A.; Schubert, O.; Plech, A.; Sönnichsen, C. Growth Kinetic of a Rod-Shaped Metal Nanocrystal. *J. Phys. Chem. C* **2009**, 113 (24), 10390-10394. https://doi.org/10.1021/jp810979r.

(19) Park, K.; Ouweleen, M.; Vaia, R. A. Product Metrics for the Manufacturability of Single-Crystal Gold Nanorods via Reaction Engineering. *ACS Appl. Mater. Interfaces* **2023**, 15 (45), 52827-52842. https://doi.org/10.1021/acsami.3c10094.

(20) Moreau, L. M.; Jones, M. R.; Roth, E. W.; Wu, J.; Kewalramani, S.; O’Brien, M. N.; Chen, B.-R.; Mirkin, C. A.; Bedzyk, M. J. The Role of Trace Ag in the Synthesis of Au Nanorods. *Nanoscale* **2019**, 11 (24), 11744-11754. https://doi.org/10.1039/C9NR03246K.

(21) Amatori, S.; Lopez, A.; Meneghini, C.; Calcabrini, A.; Colone, M.; Stringaro, A.; Migani, S.; Khalakhan, I.; Iucci, G.; Venditti, I.; Battocchio, C. Gold Nanorods Derivatized with CTAB and Hydroquinone or Ascorbic Acid: Spectroscopic Investigation of Anisotropic Nanoparticles of Different Shapes and Sizes. *Nanoscale Adv.* **2023**, 5, 3924-3933. https://doi.org/10.1039/d3na00356f.

(22) González-Rubio, G.; Kumar, V.; Llombart, P.; Díaz-Núñez, P.; Bladt, E.; Altantzis, T.; Bals, S.; Peña-Rodríguez, O.; Noya, E. G.; MacDowell, L. G.; Guerrero-Martínez, A.; Liz-Marzán, L. M. Disconnecting Symmetry Breaking from Seeded Growth for the Reproducible Synthesis of High Quality Gold Nanorods. *ACS Nano* **2019**, *13*, 4424-4435. https://doi.org/10.1021/acsnano.8b09658.

(23) Liu, X.; Yao, J.; Luo, J.; Duan, X.; Yao, Y.; Liu, T. Effect of Growth Temperature on Tailoring the Size and Aspect Ratio of Gold Nanorods. *Langmuir* **2017**, 33, 7479–7485. https://doi.org/10.1021/acs.langmuir.7b01635.

(24) Burrows, N. D.; Harvey, S.; Idesis, F. A.; Murphy, C. J. Understanding the Seed-Mediated Growth of Gold Nanorods through a Fractional Factorial Design of Experiments. *Langmuir* **2017**, 33 (8), 1891-1907. https://doi.org/10.1021/acs.langmuir.6b03606.

(25) da Silva, J. A.; Meneghetti, M. R.; New Aspects of the Gold Nanorod Formation Mechanism via Seed-Mediated Methods Revealed by Molecular Dynamics Simulations *Langmuir* **2018**, *34* (1), 366-375. https://doi.org/10.1021/acs.langmuir.7b03703.

Graphical abstract

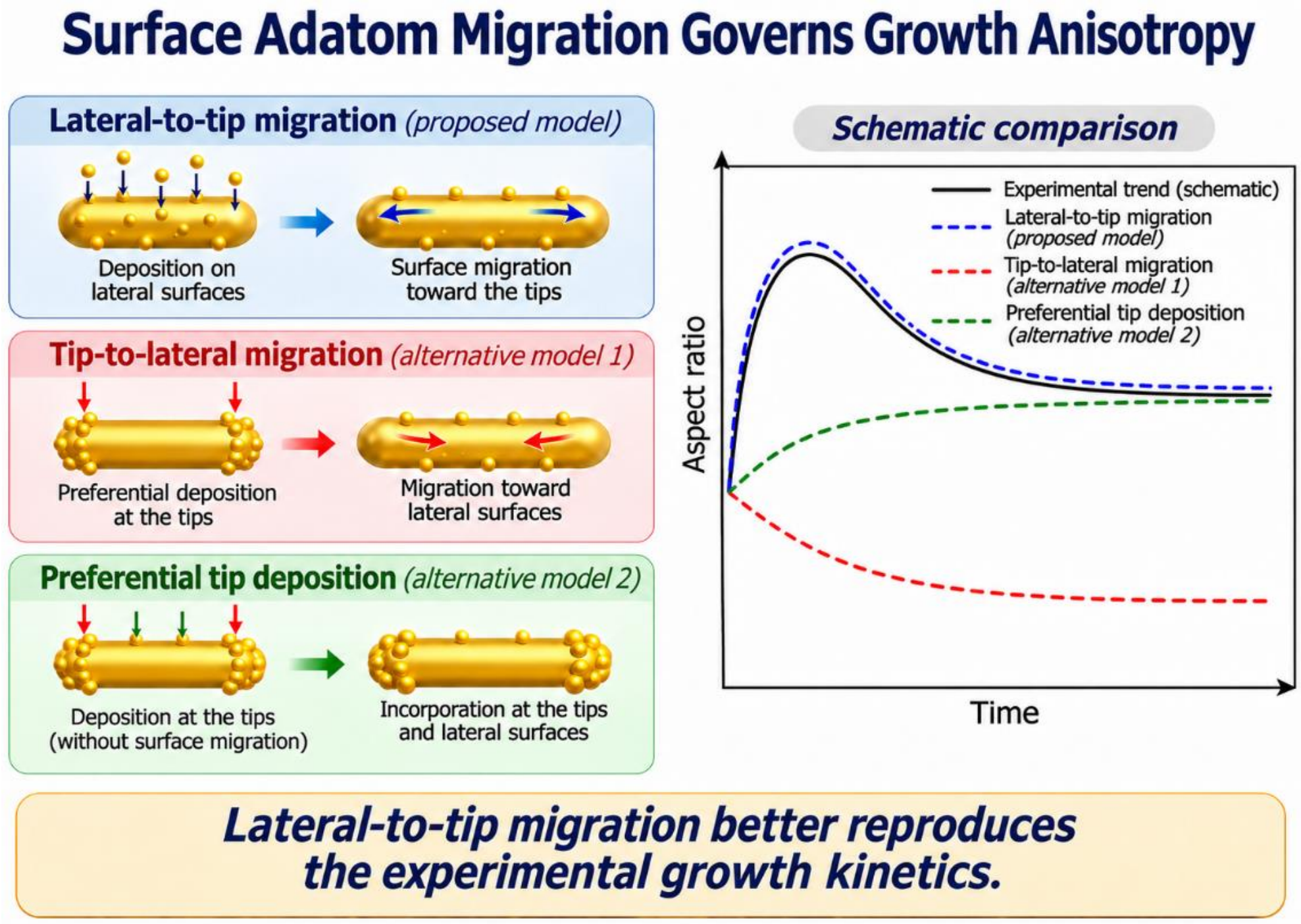

## S1. Microscopic Plausibility of Surface Adatom Migration

To assess the microscopic plausibility of the effective diffusion length obtained from the migration model, surface diffusion coefficients and characteristic mobile adatom lifetimes were estimated using migration energy barriers reported in the literature. He et al.[1] reported migration energy barriers and diffusion prefactors for clean {111} surfaces, whereas Boisvert et al.[2] reported energy barriers for atomic hopping on clean Au surfaces. The effective diffusion length inferred from the Henkel et al.[3] trajectories by the joint optimization described in Section S2 is 3.887 nm. Squaring this value and converting to SI units gives

$$D_s\tau = \ell^2 = (3.887 \times 10^{-9}\,\text{m})^2 = 1.511 \times 10^{-17}\,\text{m}^2.$$

For each migration barrier, the diffusivity and the corresponding required lifetime are calculated as

$$D_s = D_0 \exp\left(-\frac{E_D}{k_B T}\right), \qquad \tau = \frac{\ell^2}{D_s}.$$

Here, $D_0$ is the diffusion prefactor, $E_D$ the migration barrier, $k_B$ the Boltzmann constant, and $T$ the absolute temperature. For example, the first diffusivity in Table S1 gives

$$\tau = \frac{1.511 \times 10^{-17}}{1.099 \times 10^{-10}}\,\text{s} = 1.375 \times 10^{-7}\,\text{s}.$$

These estimates constrain the product of diffusivity and lifetime rather than independently determining either quantity. Clean-surface diffusivities are illustrative proxies for the effective axial diffusivity under growth conditions.

For the first two energy barriers listed in Table S1, the prefactors reported by He et al.[1] were used. For the remaining two barriers, a prefactor of 49.9 $\text{Å}^2$/ps was assumed for illustrative purposes. The corresponding mobile adatom lifetimes were then calculated from the relationship between the effective diffusion length and the surface diffusion coefficient. These results should be regarded as conditional estimates because the migration energy barriers correspond to clean Au surfaces rather than the bromide-covered interfaces present under actual growth conditions. The effective energy barriers associated with interfacet migration and the kinetics of crystalline incorporation at the terminal regions remain to be determined.

| Barrier (eV) | $D_s$ at 298 K ($\text{m}^2$/s) | Required $\tau$ (s) |
| --- | --- | --- |
| 0.212 | $1.099 \times 10^{-10}$ | $1.374 \times 10^{-7}$ |
| 0.177 | $5.066 \times 10^{-10}$ | $2.982 \times 10^{-8}$ |
| 0.220 | $9.494 \times 10^{-11}$ | $1.591 \times 10^{-7}$ |
| 0.620 | $1.632 \times 10^{-17}$ | 0.926 |

**Table S1.** Estimated surface diffusivities and mobile adatom lifetimes for different surface migration energy barriers at 298 K.

## S2. Derivation and Numerical Procedure

Let L and d denote the nanorod length and diameter, respectively, and x the initial axial position of a mobile Au adatom measured from the nanorod center. At fixed particle geometry, surface migration is represented by unbiased one-dimensional diffusion with effective axial diffusivity $D_s$. Local crystalline incorporation is modeled as an independent Poisson removal process with constant rate k. Its mean waiting time in the absence of terminal capture is $\tau = 1/k$. Desorption is neglected, and mobile adatom accumulation is assumed negligible on the growth timescale.

The terminal regions are treated as efficient incorporation sinks, consistent with the experimental and theoretical evidence discussed in Section 2 of the main text. Differences in local atomic coordination, step and kink populations, and adsorbate-modified incorporation and escape barriers can favor terminal capture.[4] Perfect absorption is the limiting approximation in which incorporation after reaching a terminal region is much faster than escape back to the lateral surface. This assumption does not imply preferential initial Au deposition, and its microscopic validity has not been independently established for the present synthesis conditions.

Let $T_e$ be the first time at which an adatom reaches either terminal boundary and $T_k$ its exponentially distributed local incorporation time. The terminal capture probability is defined by

$$u(x) = \Pr(T_e < T_k \mid X_0 = x) = \mathbb{E}_x[\exp(-kT_e)].$$

The second equality follows from the exponential survival probability conditional on the diffusion trajectory. This is a first-passage problem with removal, not a concentration profile governed directly by Fick’s law.[5]

For an interior starting point, over a short time interval $\Delta t$, the probability of remaining mobile is $1 - k\Delta t + o(\Delta t)$. The axial displacement satisfies

$$\mathbb{E}[\Delta x] = 0, \qquad \mathbb{E}[(\Delta x)^2] = 2D_s\Delta t.$$

By the Markov property, conditioning on survival and the new position gives

$$u(x) = (1 - k\Delta t)\mathbb{E}[u(x + \Delta x)] + o(\Delta t).$$

Expanding around x and averaging yields

$$\mathbb{E}[u(x + \Delta x)] = u(x) + D_s u''(x)\Delta t + o(\Delta t).$$

Substitution, subtraction of u(x), division by $\Delta t$, and passage to the limit give the backward equation

$$D_s u''(x) - ku(x) = 0.$$

The boundary conditions are

$$u(-L/2) = u(L/2) = 1.$$

An adatom starting at either boundary has already reached a terminal region. Directly deposited terminal adatoms are likewise assumed to incorporate there. The boundary values thus specify the capture event, not a terminal concentration.

The characteristic decay length follows from the ratio of the diffusion and removal terms

$$\ell^{-2} = k/D_s, \qquad \ell = \sqrt{D_s/k} = \sqrt{D_s\tau}.$$

This length is not the root-mean-square displacement. For unrestricted one-dimensional diffusion stopped at the independent exponential incorporation time,

$$\mathbb{E}\left[X_{T_k}^2 \mid X_0 = 0\right] = 2D_s\tau = 2\ell^2.$$

Thus, the root-mean-square displacement in that auxiliary problem is $\sqrt{2}\ell$. In the finite nanorod, terminal capture additionally truncates the mobile lifetime.

Dividing by $D_s$ and using the definition of $\ell$ gives $u'' - u/\ell^2 = 0$. The general solution is

$$u(x) = C_1\cosh(x/\ell) + C_2\sinh(x/\ell).$$

Applying the two boundary conditions to the general solution gives

$$C_1\cosh(L/2\ell) \pm C_2\sinh(L/2\ell) = 1.$$

Subtracting the two equations gives $C_2 = 0$; adding them gives $C_1 = 1/\cosh(L/2\ell)$. Therefore,

$$u(x) = \frac{\cosh(x/\ell)}{\cosh(L/2\ell)}.$$

The probability is symmetric about the center, has its minimum at $x = 0$, and reaches unity at both ends. For $\ell \ll L$, capture is concentrated near the terminal regions; for $\ell \gg L$, capture is nearly certain throughout the lateral surface.

Representative terminal capture probability profiles for different ratios of effective diffusion length to nanorod length are shown in Figure S10.

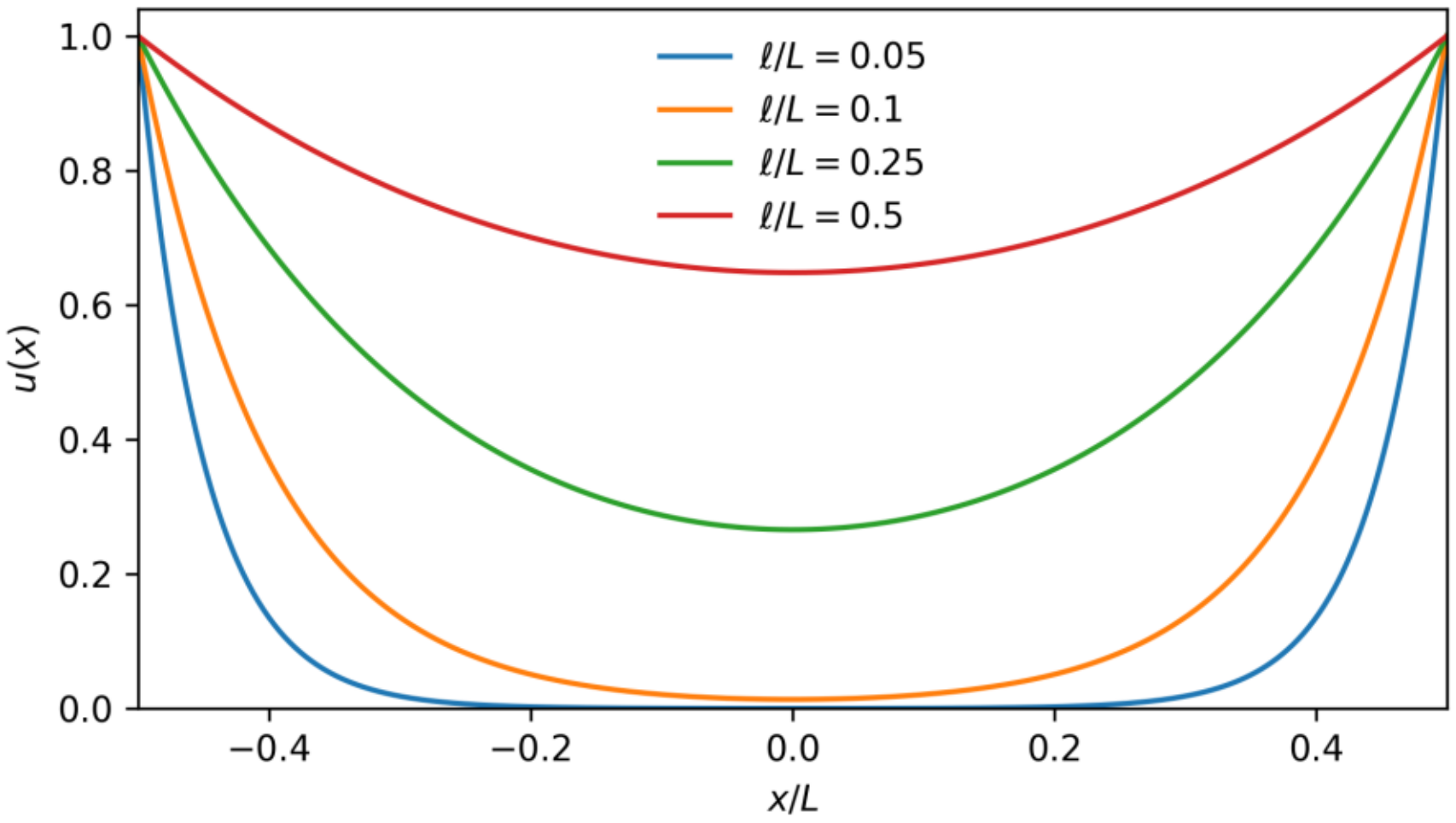

**Figure S10.** Terminal capture probability u(x) as a function of normalized axial position x/L for selected values of the ratio ℓ/L. The curves are analytical evaluations of the first-passage solution under perfectly absorbing terminal boundary conditions, not experimental data.

For a cylinder, an axial strip of width dx has area πd dx. Uniform incident flux per unit area therefore produces a uniform distribution of initial axial positions, with probability density 1/L. Averaging the terminal capture probability over these positions gives

$$P = \frac{1}{L}\int_{-L/2}^{L/2} u(x)\,dx = \frac{2\ell}{L} \tanh\left(\frac{L}{2\ell}\right).$$

P is the fraction of lateral incident atoms captured at the ends under the assumed kinetics. Its limits are zero as $\ell/L \rightarrow 0$ and unity as $\ell/L \rightarrow \infty$.

The lateral surface area is $A_l = \pi dL$, and the combined terminal area is $A_e = \pi d^2/2$. For an incident Au atomic flux $J$ per unit area, the lateral and terminal incorporation rates, expressed as numbers of atoms per unit time, are

$$\dot{N}_l = JA_l(1 - P), \qquad \dot{N}_e = J(A_e + A_l P).$$

Let Ω denote the atomic volume of Au and r = d/2 the cylinder radius. The particle volume is $V = \pi r^2 L$. Its differential separates radial and axial contributions

$$dV = 2\pi rL\,dr + \pi r^2\,dL = \frac{A_l}{2}\,dd + \frac{A_e}{2}\,dL.$$

Here, $A_l = 2\pi rL$ and $A_e = 2\pi r^2$ are the lateral area and the combined area of both ends. The factors of two arise because the diameter increases by twice the radial increment and the length increases at both ends. Equating these geometric contributions per unit time to the corresponding atomic incorporation rates multiplied by Ω gives the following volume balances

$$\frac{A_l}{2}\frac{\mathrm{d}d}{\mathrm{d}t} = \Omega J A_l (1 - P),$$

$$\frac{A_e}{2}\frac{\mathrm{d}L}{\mathrm{d}t} = \Omega J (A_e + A_l P).$$

The transverse and longitudinal growth rates are thus

$$v_d = \frac{\mathrm{d}d}{\mathrm{d}t} = 2\Omega J (1 - P),$$

$$v_L = \frac{\mathrm{d}L}{\mathrm{d}t} = 2\Omega J \left(1 + \frac{2L}{d} P\right).$$

The particle volume and its time derivative are

$$V = \frac{\pi d^2 L}{4}, \qquad v_V = \frac{dV}{dt} = \frac{\pi d L}{2} v_d + \frac{\pi d^2}{4} v_L.$$

Substituting the growth rates yields

$$v_V = \Omega J \left(\pi d L + \frac{\pi d^2}{2}\right) = \Omega J (A_l + A_e).$$

The migration-dependent terms cancel, demonstrating that surface migration redistributes the deposited Au without changing its total incorporation rate at a given geometry and incident flux. The ratio of longitudinal to transverse growth rates is

$$R = \frac{v_L}{v_d} = \frac{1 + (2L/d)P}{1 - P}.$$

In the absence of migration ($P = 0$), equal incident fluxes produce identical dimensional growth rates. For $P > 0$, longitudinal growth is enhanced at the expense of transverse growth. Differentiating the aspect ratio (AR), defined as $A = L/d$, gives

$$\frac{\mathrm{d}A}{\mathrm{d}t} = \frac{v_L}{d} - \frac{L}{d^2} v_d = \frac{v_d}{d} (R - A).$$

For positive transverse growth, the AR increases when $R > A$, decreases when $R < A$, and is stationary when $R = A$. To describe the progressive decrease in Au supply, we adopt a phenomenological constant fractional decay rate for the incident flux

$$\frac{dJ}{dt} = -\frac{J}{T_J}, \qquad J(t_0) = J_5.$$

Integrating gives

$$J(t) = J_5 \exp\left[-\frac{t - t_0}{T_J}\right], \qquad t_0 = 5 \text{ min}.$$

The reference time is chosen because the particles already exhibit anisotropic geometry. The subscript 5 denotes the flux at this time, not a numerical coefficient. The exponential law is an effective description, not an independently measured flux or a derivation from precursor depletion alone. Defining

$$B = 2\Omega J_5$$

allows the coupled growth equations to be written as

$$\frac{dd}{dt} = B\exp\left[-\frac{t - t_0}{T_J}\right](1 - P),$$

$$\frac{dL}{dt} = B\exp\left[-\frac{t - t_0}{T_J}\right]\left(1 + \frac{2L}{d}P\right).$$

B has units of length per time and represents the dimensional growth-rate scale at the reference time in the absence of redistribution. The factor 2 is geometric, as derived above. Time and $T_J$ are expressed in minutes. Numerical integration was initiated at 5 min using the dimensions obtained from these reference trajectories at that time. Only the initial particle geometry is prescribed, whereas subsequent dimensions are calculated from the model. The governing equations for both dimensions were integrated using the SciPy solve_ivp function (RK45 method, relative tolerance of $10^{-10}$ and absolute tolerance of $10^{-11}$). For each trial set (l, B, $T_J$), the coupled differential equations above are integrated from the reference dimensions at 5 min to obtain model length and diameter at all 251 reference times. The three parameters are jointly optimized by minimizing the following normalized least-squares objective function:

$$\Phi(\ell, B, T_J) = \sum_{i=1}^{N} [\left(\frac{L_i^{mod} - L_i^{ref}}{\Delta L^{ref}}\right)^2 + \left(\frac{d_i^{mod} - d_i^{ref}}{\Delta d^{ref}}\right)^2]$$

where the superscripts mod and ref denote the model-calculated and reference dimensions, respectively, and $\Delta L^{ref}$ and $\Delta d^{ref}$ represent the corresponding reference growth increments between 5 and 30 min. The optimization was performed using the nonlinear least-squares algorithm implemented in the SciPy least_squares function, with $N = 251$ equally spaced time points over this interval. Normalization by the reference growth increments accounts for the different magnitudes of longitudinal and transverse growth. To test whether a gradual evolution of surface kinetics improves the constant-length approximation, we introduce a phenomenological constant fractional decay rate

$$\frac{d\ln\ell}{dt} = -\lambda, \qquad \ell(t_0) = \ell_5.$$

Integration yields

$$\ell(t) = \ell_5\exp[-\lambda(t - t_0)], \qquad t_0 = 5\,\text{min}.$$

This positive, one-parameter extension is a sensitivity test rather than a microscopic kinetic law. Since

$$\frac{d\ln \ell}{dt} = \frac{1}{2}\left(\frac{d\ln D_s}{dt} - \frac{d\ln k}{dt}\right),$$

a positive $\lambda$ can represent a net decrease in diffusivity, an increase in incorporation rate, or both. Changes in surface structure or incorporation-site populations could produce such behavior, but the dimensional trajectories cannot identify the individual contributions. The assumed decay is not derived from the flux-dependent closure in Section S5. Here, $\ell_5$ is the effective diffusion length at 5 min and $\lambda$ is its characteristic decay constant. Using the same numerical integration settings and objective function, simultaneous optimization of $\ell_5$, $\lambda$, $B$, and $T_j$ yielded values of 4.135 nm, 0.01425 $min^{-1}$, 1.021 nm $min^{-1}$, and 7.143 min, respectively. The corresponding RMSE values were 0.068 nm for length and 0.016 nm for diameter.

The diffusion length obtained by this procedure is a global trajectory-fit parameter. It is not obtained by averaging independently inverted interval values. For comparison, rearranging the instantaneous growth-rate ratio gives

$$P = \frac{R - 1}{R + 2L/d}.$$

At fixed L, the function $P = (2\ell/L)\tanh(L/2\ell)$ increases monotonically from zero to unity. Hence, for $0 < P < 1$, a unique finite positive diffusion length can be obtained by numerical inversion. Replacing instantaneous rates by finite differences and geometry by interval averages provides only an approximate interval estimate, as used in Section S7. Section S4 instead fits the geometric trajectory d(L), and Section S7 fits L(d) for the HQ data. Sections S8 and S9 infer diffusion lengths from final geometries at prescribed volumes.

## S3. Contribution of Surface Adatom Migration to Growth Anisotropy

To isolate the contribution of surface adatom migration from that of the exponential supply law, the Henkel et al. reference trajectories were fitted with and without lateral-to-tip migration.[3] Both calculations used the same initial geometry at 5 min, 251 equally spaced times between 5 and 30 min, and dimensional residuals normalized by the respective reference growth increments over this interval. The reference trajectories were reconstructed from the published exponential fits (eq. 4 and growth parameters in ref 3), rather than from individual SAXS observations.

Migration was suppressed by setting the transfer probability $P$ to zero (the zero-diffusion-length limit). Under equal incident flux per unit area, the longitudinal and transverse growth velocities then become identical. The supply amplitude $B$ and decay time $T_j$ were independently reoptimized for both models, while the effective diffusion length was fitted only in the migration model. Thus, the comparison tests whether the common exponential supply law alone can reproduce the coupled dimensional evolution.

| Parameter or error | With migration | Without migration |
| --- | --- | --- |
| Diffusion length (nm) | 3.887 | 0 (fixed) |
| $B$ (nm/min) | 1.033 | 0.936 |
| $T_j$ (min) | 7.044 | 7.292 |
| Length RMSE (nm) | 0.119 | 8.853 |
| Diameter RMSE (nm) | 0.033 | 0.911 |
| Aspect-ratio RMSE | 0.018 | 0.857 |

**Table S2.** Optimized parameters and root-mean-square errors for the two models.

Suppressing migration increases the longitudinal and transverse errors by factors of approximately 75 and 28, respectively (Table S2). The AR decreases monotonically in the absence of migration, whereas the migration model reproduces the maximum observed in the reference trajectory (Figure S1). This comparison establishes the contribution of surface redistribution within the equal-flux framework, rather than proving the uniqueness of the proposed mechanism. Alternative mechanisms involving preferential deposition are examined separately.

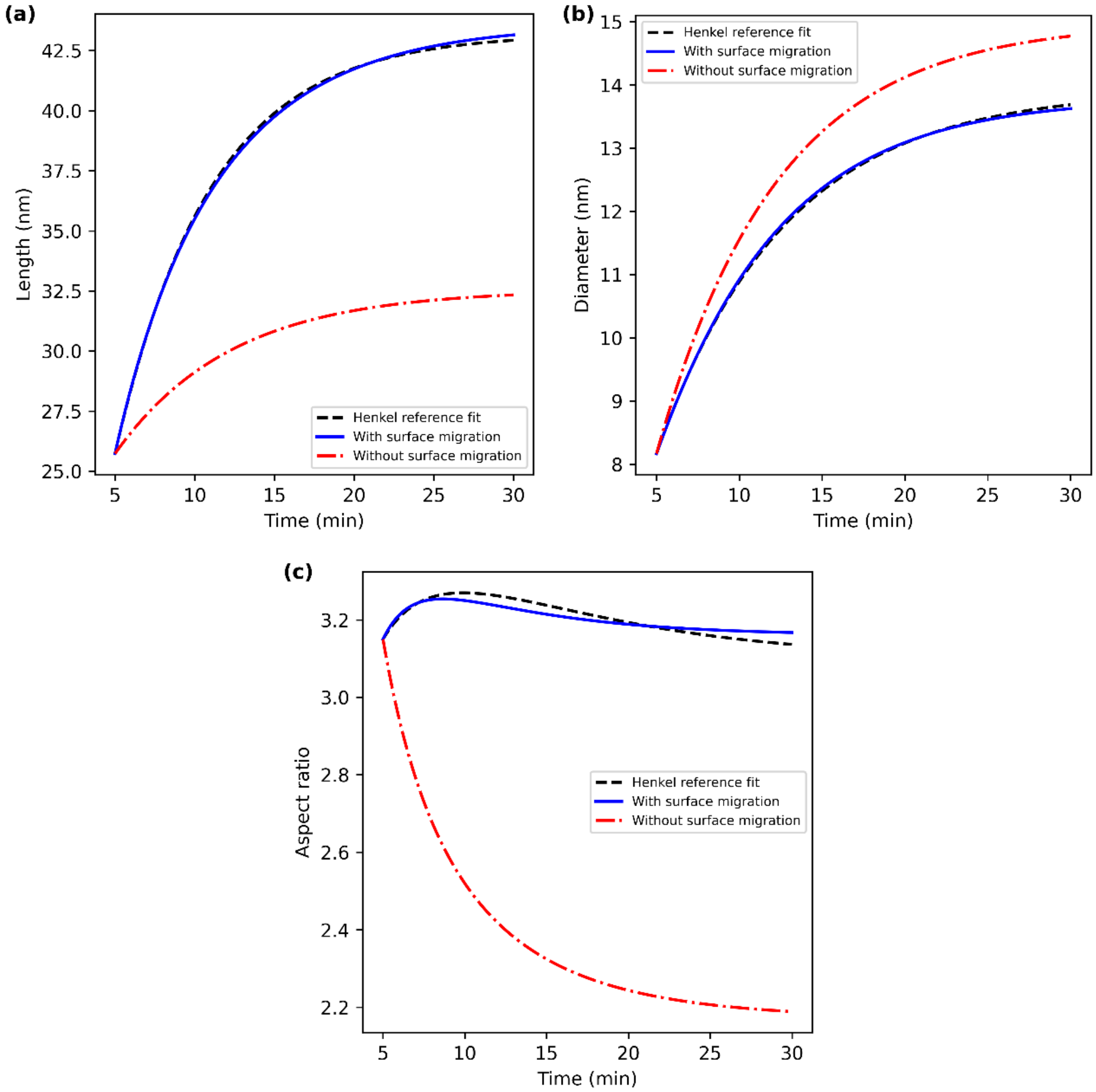

**Figure S1.** Comparison of (a) longitudinal growth, (b) transverse growth, and (c) AR evolution with and without surface adatom migration. Dashed black lines represent the published Henkel et al. reference fits. Solid blue lines represent the migration model. Dash-dotted red lines represent the independently refitted model without migration. Both models use the same initial geometry and fitting interval.

## S4. Transferability of the Effective Surface Diffusion Length Using the Experimental Data of Moreau et al.

The experimental growth data reported by Moreau et al.[6] were analyzed to evaluate the ability of the proposed migration model to describe the morphological evolution of AuNRs under independent experimental conditions. The experimental dimensions and ARs in Table S3 were extracted from Table S1 of the Supporting Information of ref 6. The reported width was adopted as the effective diameter in the cylindrical approximation. The standard deviations (SD) characterize the particle distributions rather than uncertainties in the mean dimensions. The reported ARs were retained without recalculation from the mean dimensions.

| Time (min) | $L$ ± SD (nm) | $d$ ± SD (nm) | AR ± SD |
| --- | --- | --- | --- |
| 8 | 9.6 ± 2.5 | 6.3 ± 0.9 | 1.5 ± 0.5 |
| 12 | 23.1 ± 3.9 | 6.3 ± 0.7 | 3.6 ± 0.7 |
| 16 | 33.6 ± 3.5 | 8.0 ± 0.7 | 4.2 ± 0.6 |
| 20 | 34.7 ± 4.5 | 9.0 ± 1.0 | 3.8 ± 0.7 |
| 25 | 43.1 ± 4.8 | 11.2 ± 1.4 | 3.9 ± 0.6 |
| 30 | 48.0 ± 5.4 | 12.2 ± 1.5 | 3.9 ± 0.7 |
| 45 | 50.9 ± 5.3 | 13.7 ± 1.9 | 3.7 ± 0.6 |
| 120 | 54.4 ± 4.4 | 14.9 ± 1.4 | 3.7 ± 0.4 |

**Table S3.** Experimental AuNR dimensions and ARs reported by Moreau et al. (Table S1 of their Supporting Information).

Dividing the transverse growth rate by the longitudinal growth rate in Section S2 eliminates the common incident deposition flux under the assumption of equal direct fluxes per unit area. For positive longitudinal growth, the resulting differential equation is

$$\frac{\mathrm{d}d}{\mathrm{d}L} = \frac{1 - P}{1 + (2L/d)P}$$

Here, $P$ is the spatially averaged migration probability defined in Section S2. The equation was integrated using length as the independent variable, with the measured diameter at the beginning of each selected growth window as the initial condition. Subsequent diameters were calculated continuously without reinitialization. The RK45 method was used with relative and absolute tolerances of $10^{-10}$ and $10^{-11}$, respectively, and a maximum length step of 0.2 nm. The effective diffusion length was either optimized by bounded scalar minimization of the unweighted diameter RMSE over 0.01–100 nm or fixed at 3.887 nm, the value obtained from Henkel et al.[3]

| Window (min) | Fitted $\ell$ (nm) | Fit RMSE (nm) | Transfer RMSE (nm) | Transfer excl. initial (nm) |
| --- | --- | --- | --- | --- |
| 8–120 | 5.806 | 0.690 | 3.840 | 4.105 |
| 12–120 | 4.426 | 0.258 | 0.903 | 0.976 |
| 16–120 | 3.970 | 0.363 | 0.373 | 0.409 |
| 20–120 | 4.841 | 0.208 | 0.927 | 1.037 |

**Table S4.** Sensitivity of the fitted effective diffusion length and the accuracy of parameter transfer to the initial growth time. Fit and transfer RMSE values include the imposed initial diameter unless otherwise indicated.

As shown in Table S4, the agreement obtained using the effective diffusion length determined from Henkel et al. depends on the initial growth time. For the 16-120 min interval, transferring this parameter increases the diameter RMSE only from 0.363 to 0.373 nm relative to the independently optimized model. Excluding the imposed initial diameter, the transfer RMSE is 0.409 nm.

| Time (min) | Experimental $d$ (nm) | Full-window fit (nm) | Henkel et al. transfer (nm) |
| --- | --- | --- | --- |
| 8 | 6.300 | 6.300 | — |
| 12 | 6.300 | 7.532 | — |
| 16 | 8.000 | 9.198 | 8.000 |
| 20 | 9.000 | 9.407 | 8.292 |
| 25 | 11.200 | 11.218 | 10.841 |
| 30 | 12.200 | 12.450 | 12.585 |
| 45 | 13.700 | 13.240 | 13.704 |
| 120 | 14.900 | 14.254 | 15.139 |

**Table S5.** Experimental and calculated diameters for the full-window fit and the transfer of the Henkel et al. parameter starting at 16 min.

Figure S2 compares the experimental diameters with the full-window fit and the trajectory calculated using the effective diffusion length determined from Henkel et al.[3] The deviations at earlier growth times indicate limitations of the constant effective diffusion length approximation. Since the initial growth time was selected retrospectively and the experimental lengths were used as input, this analysis establishes conditional transferability rather than an independent prediction of the entire growth trajectory.

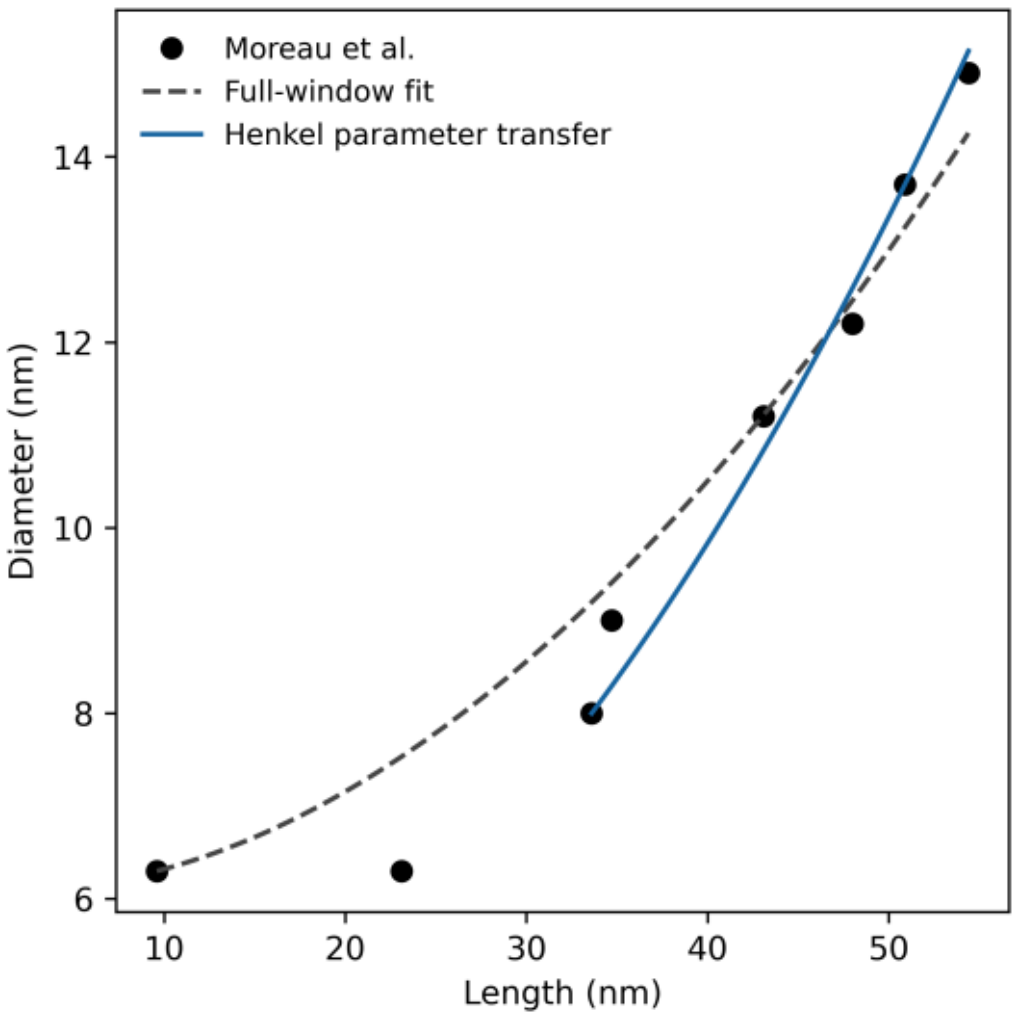

**Figure S2.** Experimental diameters of AuNRs reported by Moreau et al. as a function of length, compared with the full-window migration model fit and the trajectory calculated using the effective diffusion length obtained from Henkel et al. The transfer starts at 16 min.

## S5. Sensitivity of Growth Anisotropy to Flux-Dependent Crystalline Incorporation

The phenomenological kinetic relationship introduced in Section 3.3 of the main text assumes $k = k_0 + \alpha J$ and constant surface diffusivity. The reference flux $J_5$ and diffusion length $\ell_5$ correspond to the beginning of the Henkel et al. fitting interval. Defining $k_5 = k_0 + \alpha J_5$, we introduce the dimensionless fraction f of flux-dependent incorporation and the relative flux j

$$f = \frac{\alpha J_5}{k_5}, \qquad j = \frac{J}{J_5}.$$

For nonnegative $k_0$ and $\alpha J_5$, f is the fraction of the reference incorporation rate attributable to flux-dependent processes, not a migration probability. Since $k_0/k_5 = 1 - f$,

$$\frac{k}{k_5} = \frac{k_0 + \alpha J_5 j}{k_5} = 1 - f + fj.$$

Assuming constant $D_s$ and positive k gives

$$\frac{\ell(j)}{\ell_5} = \sqrt{\frac{k_5}{k}} = \frac{1}{\sqrt{1 - f + fj}}.$$

The limiting cases $f = 0$ and $f = 1$ represent entirely flux-independent and entirely flux-dependent incorporation, respectively. The latter requires positive flux for a finite diffusion length.

For $0 \leq f \leq 1$, a decreasing deposition flux during growth increases $\ell$ when $f > 0$. This effect competes with the reduction in migration probability associated with increasing nanorod length. To assess this coupling, the Henkel et al.[3] reference trajectories were fitted for fixed values of $f$ using the objective function and numerical integration settings described in Section S2. For each fixed $f$, $\ell_5$, $B$, and $T_j$ were independently optimized. Among the investigated values, $f = 0$ gives the lowest dimensional errors (Table S6). At $f = 0.5$, the longitudinal and transverse RMSE values increase by factors of approximately 2.0 and 2.2, respectively, whereas at $f = 1$ the instantaneous longitudinal-to-transverse growth-rate ratio ($R = v_{\mathrm{L}}/v_{\mathrm{d}}$, as defined in Section S2) reaches 16.70 at 30 min, compared with the reference value of 1.51 (Figure S3). These results indicate that the assumed dependence on instantaneous flux alone, with constant $D_s$ and $k_0$, does not improve the description of the Henkel et al. trajectories. This limitation concerns the additional kinetic closure rather than the underlying migration mechanism. Changes in surface structure or incorporation-site density may also influence the effective diffusion length during growth.

| $f$ | $\ell_5$ (nm) | $B$ (nm/min) | $T_j$ (min) | RMSE $L/d$ (nm) | $R$ at 30 min |
| --- | --- | --- | --- | --- | --- |
| 0 | 3.887 | 1.033 | 7.044 | 0.119 / 0.033 | 2.61 |
| 0.1 | 3.808 | 1.035 | 7.021 | 0.134 / 0.039 | 2.67 |
| 0.25 | 3.683 | 1.040 | 6.981 | 0.164 / 0.049 | 2.79 |
| 0.5 | 3.445 | 1.051 | 6.893 | 0.238 / 0.074 | 3.11 |
| 0.75 | 3.145 | 1.067 | 6.762 | 0.365 / 0.114 | 3.87 |
| 1 | 2.661 | 1.084 | 6.647 | 0.775 / 0.197 | 16.70 |

**Table S6.** Sensitivity of the optimized growth parameters and model errors to the contribution of flux-dependent crystalline incorporation.

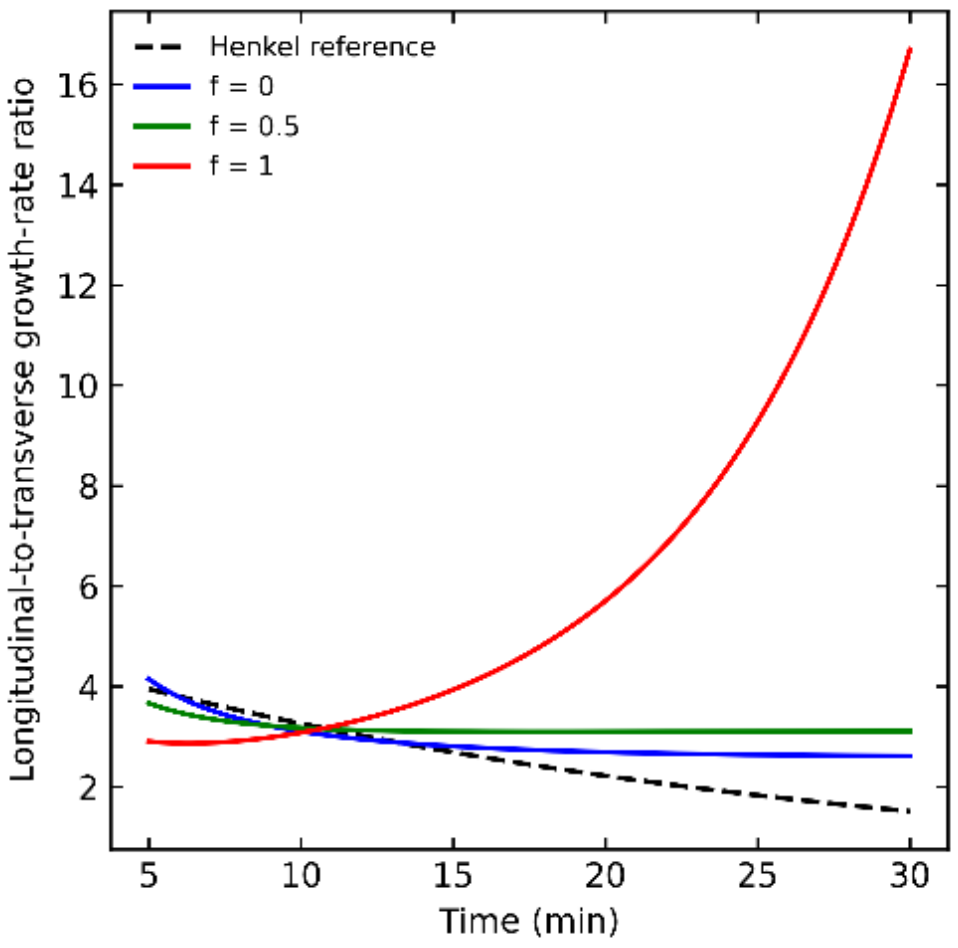

**Figure S3.** Temporal evolution of the instantaneous longitudinal-to-transverse growth-rate ratio for different values of $f$. The remaining kinetic parameters were independently optimized for each fixed f using the Henkel et al. reference trajectories.

To examine the effect of deposition flux independently of the total amount of deposited Au, the growth equations were integrated using particle volume $V$ as the independent variable, following the numerical procedure described in Section S6. The initial geometry and final volume were reconstructed from the Henkel et al.[3] reference trajectories at 5 and 30 min, respectively. The flux was constant within each scenario, with $j = 1$ and $j = 0.1$ for the reference and slow-flux conditions. For each $f$, the corresponding diffusion lengths were calculated from the normalized kinetic relationship above, using the optimized reference diffusion lengths reported in Table S6. Dividing the dimensional growth rates by the volumetric growth rate gives

$$\mathrm{d}L/\mathrm{d}V = \frac{1 + (2L/d)P}{(\pi/4)[d^2(1 + (2L/d)P) + 2Ld(1 - P)]}$$

$$\mathrm{d}d/\mathrm{d}V = \frac{1 - P}{(\pi/4)[d^2(1 + (2L/d)P) + 2Ld(1 - P)]}$$

Table S7 summarizes the resulting final ARs. In the limiting case $f = 1$, a tenfold reduction in flux increases the final AR by 61.2% at fixed final volume. This trend is qualitatively consistent with the higher AR reported by Park et al.[7] for HQ-mediated growth relative to AA-mediated growth. The calculations are controlled numerical experiments rather than direct fits to those experimental data. Differences in synthesis conditions, particle geometry and final volume, together with the distinction between reduction rate and incident deposition flux, preclude a direct quantitative comparison.

| $f$ | Reference final AR | Slow-flux final AR | Increase (%) |
| --- | --- | --- | --- |
| 0 | 3.166 | 3.166 | 0.0 |
| 0.1 | 3.144 | 3.197 | 1.7 |
| 0.25 | 3.107 | 3.254 | 4.7 |
| 0.5 | 3.039 | 3.391 | 11.6 |
| 0.75 | 2.953 | 3.653 | 23.7 |
| 1 | 2.817 | 4.542 | 61.2 |

**Table S7.** Predicted final ARs for reference and tenfold lower Au deposition fluxes at different values of $f$. Both scenarios use identical initial geometries and final particle volumes.

## S6. Predicted Nanorod Morphologies under Different Au Deposition Fluxes

To isolate the influence of Au deposition kinetics on particle morphology, the growth equations derived in Section S2 were integrated using particle volume rather than time as the independent variable. The calculations adopt the limiting case of entirely flux-dependent crystalline incorporation ($f = 1$) described in Section S5, with constant surface diffusivity. For each scenario, the incident flux is held constant and the effective diffusion length is determined from the normalized flux relationship defined in Section S5, using $J_5$ as the reference flux.

Dividing the longitudinal and transverse growth rates by the volumetric growth rate gives

$$\frac{\mathrm{d}(L,d)}{\mathrm{d}V} = \frac{(a,b)}{\frac{\pi d^2 a}{4} + \frac{\pi d L b}{2}}$$

where

$$a = 1 + \frac{2LP}{d}, \; b = 1 - P$$

Here, $P$ is the spatially averaged migration probability defined in Section S2. The equations were integrated using RK45 with relative and absolute tolerances of $10^{-9}$ and $10^{-10}$, respectively. For the calculations presented in Figure 3 of the main text, the initial length and diameter were 25.729 and 8.168 nm, respectively, and the reference effective diffusion length was 3.887 nm. All scenarios were integrated to the same final volume ($V = 2V_0$). The resulting dimensions and ARs are summarized in Table S8.

| $J/J_5$ | $\ell$ **(nm)** | $L$ **(nm)** | $d$ **(nm)** | **AR** |
| --- | --- | --- | --- | --- |
| 1.000 | 3.887 | 33.124 | 10.181 | 3.254 |
| 2.000 | 2.749 | 31.767 | 10.396 | 3.056 |
| 5.000 | 1.738 | 30.568 | 10.598 | 2.884 |
| 10.000 | 1.229 | 29.968 | 10.703 | 2.800 |
| 100.000 | 0.389 | 28.983 | 10.883 | 2.663 |

**Table S8.** Predicted effective surface diffusion lengths, final nanorod dimensions, and ARs for different relative Au deposition fluxes ($J/J_5$), assuming constant surface diffusivity, entirely flux-dependent crystalline incorporation, and a fixed final particle volume ($V = 2V_0$).

Under these assumptions, a hundredfold increase in the deposition flux decreases the final AR from 3.254 to 2.663. The particles remain elongated because the calculations start from an anisotropic geometry and are restricted to a finite increase in volume. These results illustrate a reduction in growth anisotropy rather than a transition to spherical particles and represent conditional model predictions, not fits to experimental dimensions.

## S7. Determination of the Effective Surface Diffusion Length for HQ-Mediated Growth

The experimental data in Table S9 were extracted from Table S2 of the Supporting Information of Vigderman and Zubarev.[8] The reported standard deviations (SD) characterize particle size distributions rather than uncertainties in the mean dimensions. The reported ARs are retained in Table S9, since the mean particle AR need not equal the ratio of mean dimensions.

| Time (h) | $L$ ± SD (nm) | Waist diameter ± SD (nm) | Tip diameter ± SD (nm) | Reported AR | Volume ($nm^3$) |
| --- | --- | --- | --- | --- | --- |
| 3 | 84.97 ± 11.65 | 12.25 ± 1.13 | 12.25 ± 1.13 | 6.94 | 10014 |
| 5 | 117.79 ± 13.31 | 15.57 ± 1.56 | 15.57 ± 1.56 | 7.57 | 22425 |
| 7 | 141.65 ± 16.04 | 18.04 ± 2.02 | 19.04 ± 2.13 | 7.85 | 38247 |
| 9 | 153.46 ± 13.49 | 21.19 ± 1.36 | 23.42 ± 1.52 | 7.24 | 59957 |
| 11 | 154.25 ± 19.12 | 22.17 ± 2.22 | 24.53 ± 2.84 | 6.96 | 66032 |
| 12 | 161.10 ± 19.18 | 23.72 ± 1.76 | 26.48 ± 1.73 | 6.63 | 79710 |

**Table S9.** Experimental dimensions, ARs, and particle volumes of AuNRs synthesized using HQ as the reducing agent at different growth times, as reported by Vigderman and Zubarev (Table S2 of the Supporting Information of ref 8).

The progressive difference between the waist and terminal diameters (Figure S4) motivates the use of an effective diameter in the cylindrical approximation. The effective diameter is defined as the arithmetic mean of the two measured diameters and is not a volume-equivalent diameter

$$d = \frac{d_{\text{waist}} + d_{\text{tip}}}{2}$$

Eliminating the common incident flux from the growth equations in Section S2 gives the geometric growth equation

$$\mathrm{d}L/\mathrm{d}d = (1 + 2LP/d)/(1 - P)$$

where $P$ is the spatially averaged migration probability defined in Section S2. The equation was integrated using the experimental effective diameter as the independent variable, starting from the measured geometry at 3 h ($L$ = 84.97 nm and $d$ = 12.25 nm). The effective diffusion length was assumed constant throughout the integration and determined by minimizing the mean squared longitudinal residual over the six experimental points, including the imposed initial condition

$$\text{MSE}(\ell) = \frac{1}{6}\sum_{i=1}^{6}\left[L_{\text{model}}(d_i;\ell) - L_{\text{exp},i}\right]^2$$

| Time (h) | Effective $d$ (nm) | Measured $L$ (nm) | Predicted $L$ (nm) | Residual (nm) |
| --- | --- | --- | --- | --- |
| 3 | 12.250 | 84.97 | 84.97 | +0.00 |
| 5 | 15.570 | 117.79 | 113.00 | -4.79 |
| 7 | 18.540 | 141.65 | 132.45 | -9.20 |
| 9 | 22.305 | 153.46 | 152.87 | -0.59 |
| 11 | 23.350 | 154.25 | 157.95 | +3.70 |
| 12 | 25.100 | 161.10 | 166.01 | +4.91 |

**Table S10.** Experimental and calculated longitudinal dimensions of AuNRs grown using HQ, together with the effective diameters and length residuals (calculated minus measured).

Numerical integration employed the RK45 method with relative and absolute tolerances of $10^{-10}$. Bounded scalar minimization over the interval 0.01-100 nm yielded an effective diffusion length of 16.2384 nm and a length RMSE of 4.930 nm (Table S10). Using the waist diameter alone yielded 17.4388 nm and an RMSE of 4.2543 nm, preserving the contrast with the effective diffusion length obtained for AA-mediated growth. Because the measured diameters are supplied as input, this analysis describes the geometric growth trajectory rather than independently predicting its time dependence. To examine the variation in growth anisotropy between successive experimental times, the growth-rate ratio was estimated from finite differences in the measured length and effective diameter. Using the mean geometry of each interval, the migration probability was inferred by rearranging the growth-rate ratio derived in Section S2

$$R = \Delta L/\Delta d, \quad P = (R - 1)/(R + 2\bar{L}/\bar{d})$$

For admissible probabilities, the corresponding effective diffusion length was obtained by inverting the migration probability expression at the mean interval length. The results are summarized in Table S11.

| Interval (h) | Velocity ratio | Inferred $P$ (%) | Effective $\ell$ (nm) |
| --- | --- | --- | --- |
| 3–5 | 9.886 | 36.32 | 18.57 |
| 5–7 | 8.034 | 30.26 | 19.68 |
| 7–9 | 3.137 | 12.15 | 8.96 |
| 9–11 | 0.756 | Not admissible | — |
| 11–12 | 3.914 | 17.21 | 13.57 |

**Table S11.** Estimated growth-rate ratios, migration probabilities, and effective surface diffusion lengths for successive growth intervals.

The estimates in Table S11 are finite-difference growth-rate ratios and effective migration probabilities inferred using the mean interval geometry, rather than instantaneous quantities or exact time averages of the migration probability. Their variation may reflect changes in surface kinetics, but the finite sampling intervals and uncertainties in the measured dimensions limit microscopic interpretation. For the 9-11 h interval, the growth-rate ratio is below unity, yielding a negative inferred migration probability that is physically inadmissible under the equal incident flux assumption. The reported particle size distributions are insufficient to establish the statistical significance of this discrepancy.

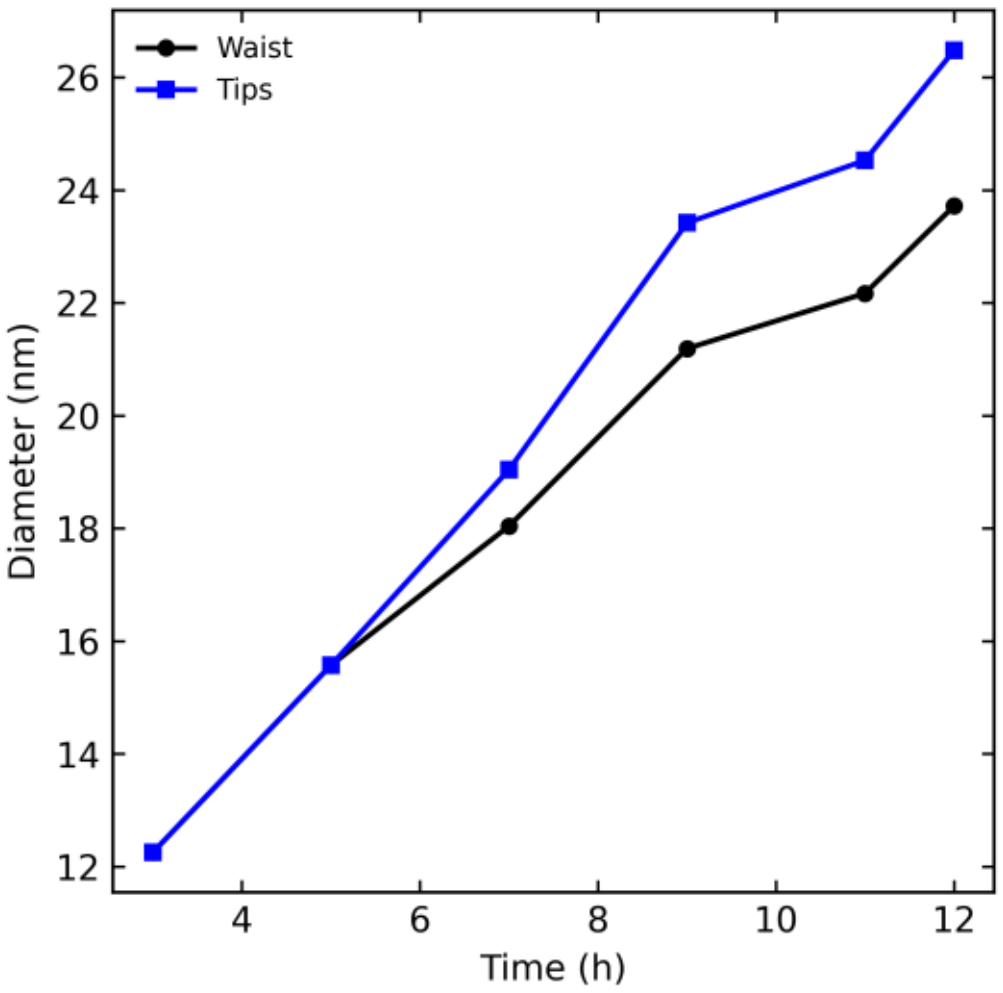

**Figure S4.** Temporal evolution of the experimental waist and tip diameters of AuNRs synthesized using HQ as the reducing agent, as reported by Vigderman and Zubarev (Table S2 of the Supporting Information of ref 8). The larger tip diameter at later growth stages indicates a departure from cylindrical geometry toward a dogbone-like morphology. The effective diameter used in the model is the arithmetic mean of the waist and tip diameters; it is a geometric proxy rather than a volume-equivalent diameter. The cylindrical model does not resolve the axial variation of transverse growth and cannot independently predict tip enlargement.

## S8. Acidity Dependence of the Effective Surface Diffusion Length

The mean lengths and widths measured by transmission electron microscopy (TEM) for disconnected growth at 18 °C were extracted from Table S4 of the Supporting Information of González-Rubio et al.[9] The ARs were calculated from the reported mean dimensions. The initial geometry was assumed to be $L_0 = 9.5$ nm and $d_0 = 4.8$ nm, although its applicability to this experimental series has not been independently verified.

For each acidity condition i, the final cylindrical volume $V_i = \pi d_i^2 L_i/4$ was calculated from the measured mean dimensions. The growth equations in Section S6 were integrated from the assumed initial geometry to $V_i$ using the numerical integration procedure described in that section, treating the effective diffusion length as constant within each trajectory. The individual diffusion length $\ell_i$ was inferred using Brent’s root-finding method over the interval 0.01-100 nm to solve the scalar equation

$$AR(V_{\mathrm{i}};\ \ell_{\mathrm{i}}) - L_{\mathrm{i}}/d_{\mathrm{i}} = 0$$

The acidity dependence of the inferred diffusion lengths was then represented by the empirical power law

$$\ell(H) = C(H/80)^{\mathrm{m}}$$

where $H$ = [HCl]/[$HAuCl_4$], $C$ is the effective diffusion length at $H = 80$, and $m$ is a dimensionless exponent. Ordinary least-squares regression in logarithmic space minimizes

$$\sum_{i} \left[\ln(\ell_i/C) - m\ln(H_i/80)\right]^2$$

The regression yielded $C = 5.575$ nm and $m = 0.486$. The fitted diffusion length at each acidity was used to integrate the growth equations again up to the corresponding experimental final volume. Table S12 summarizes the inferred and fitted diffusion lengths and reconstructed dimensions.

For the leave-one-out analysis shown in Figure 5 of the main text, each acidity condition was successively excluded from the logarithmic regression. The coefficients $C$ and $m$ were recalibrated using the remaining four conditions. The resulting power law was evaluated at the excluded acidity, and the growth equations were integrated using this diffusion length and the experimental final volume of the excluded condition. Thus, the excluded AR was not used in calibration, although its final volume was retained as an input. No direct relationship between acidity and Au deposition flux was imposed. The analysis evaluates the robustness of the empirical acidity dependence under the assumed initial geometry and prescribed final volumes, rather than independently predicting both final dimensions.

| $H$ | $L$ (TEM) (nm) | $d$ (TEM) (nm) | $\ell$ (inferred) (nm) | $\ell$ (fit) (nm) | $L$ (fit) (nm) | $d$ (fit) (nm) |
| --- | --- | --- | --- | --- | --- | --- |
| 40.00 | 60.00 | 18.50 | 4.14 | 3.98 | 58.85 | 18.68 |
| 60.00 | 64.00 | 18.00 | 4.67 | 4.85 | 65.30 | 17.82 |
| 80.00 | 69.00 | 17.00 | 5.46 | 5.57 | 69.83 | 16.90 |
| 120.00 | 78.00 | 16.00 | 6.74 | 6.79 | 78.31 | 15.97 |
| 160.00 | 86.00 | 15.00 | 8.02 | 7.81 | 84.58 | 15.13 |

**Table S12.** TEM mean dimensions, inferred and calibrated effective surface diffusion lengths, and reconstructed final dimensions for different acid-to-Au molar ratios.

## S9. Temperature Dependence of the Effective Surface Diffusion Length

The final TEM mean dimensions reported by Liu et al.[10] for CTAB-NaOL-mediated growth at 21-35 °C (Table 1 of ref 10) were used rather than the dimensions obtained from normal-distribution fits. Both measurements at 22 °C were retained. The AR used in the calculations is the ratio of the mean dimensions, which need not equal the mean of the individual particle ARs. The effective surface diffusion length is related to the temperature-dependent surface diffusivity and local incorporation rate constant by

$$\ell(T) = \sqrt{\frac{D_s(T)}{k(T)}}$$

Assuming effective Arrhenius laws with temperature-independent prefactors, $D_s$ and $k$, where $\mathrm{k_B}$ is the Boltzmann constant, $T$ is the absolute temperature, and the activation energies are expressed per atom, gives

$$D_s = D_0 \exp\left(-\frac{E_D}{k_B T}\right), \qquad k = A_k \exp\left(-\frac{E_k}{k_B T}\right)$$

$$\ln \ell = \frac{1}{2} \ln\left(\frac{D_0}{A_k}\right) + \frac{E_k - E_D}{2 k_B T}$$

Thus, $\ell$ decreases with increasing temperature when $E_k > E_D$. The difference $\Delta E = E_k - E_D$ is an apparent activation-energy difference because temperature-dependent deposition flux, surfactant coverage, and incorporation-site populations may contribute to the effective incorporation kinetics. The growth equations in Section S6 were integrated using particle volume as the independent variable. The initial geometry ($L_0$ = 9.5 nm and $d_0$ = 4.8 nm) was adopted from Section S8 as an illustrative assumption rather than a measured seed geometry for the experiments of Liu et al. For each experimental condition, the final cylindrical volume calculated from the measured mean dimensions was imposed, and $\ell$ was held constant along the corresponding growth trajectory. Using the notation of Section S6, with $a = 1 + 2LP/d$ and $b = 1 - P$, the equation integrated in logarithmic volume is

$$\frac{\mathrm{d}L}{\mathrm{d}\ln V} = \frac{Va}{\pi d^2 a/4 + \pi d L b/2}$$

The diameter was recovered from volume conservation. Integration was performed using RK45 with relative and absolute tolerances of $10^{-8}$ and $10^{-9}$, respectively. Brent’s root-finding method was used to infer $\ell$ over the search interval of 0.01–100 nm by matching the calculated final length to the measured value. Ordinary least-squares regression of $\ln \ell$ against $1/T$, with $T$ in kelvin, yielded $\Delta E$ = 0.804 eV from the slope $\Delta E/(2k_B)$. The fitted Arrhenius relationship was then used to reconstruct the final dimensions at each experimental volume (Table S13). The sensitivity to the assumed initial geometry was assessed by repeating the inference and Arrhenius regression for initial dimensions of 6 × 4 nm and 15 × 6 nm, yielding $\Delta E$ values of 0.742 and 0.909 eV, respectively. The positive sign of $\Delta E$ is retained across the three investigated geometries, although its magnitude depends on the assumed initial dimensions. Using the diffusion barriers discussed in Section S1 and the reconstructed {100} surface barrier reported by Trembulowicz et al.[11] as illustrative reference scales, $E_D$ values of 0.20 and 0.32 eV yield apparent $E_k$ values of 1.00 and 1.12 eV, respectively. These estimates do not establish elementary incorporation barriers or independently determine the effective diffusivity under growth conditions. Because the final volume is imposed, the reconstructed length and diameter are not independent model outputs.

For the leave-one-temperature-out analysis, all observations at a given temperature were excluded from the ordinary least-squares regression of ln ℓ against 1/T. Both observations at 22 °C were excluded together, giving 11 folds for 12 observations. The fitted relationship from the remaining observations was evaluated at the excluded temperature and the growth equations were integrated using the resulting diffusion length and the corresponding experimental final volume. RMSE was calculated over all 12 observations, with AR calculated as L/d. The full calibration yielded RMSE values of 2.02 nm, 0.48 nm and 0.081 for length, diameter and AR, respectively. The corresponding cross-validation errors were 2.60 nm, 0.64 nm and 0.096. The excluded morphology was not used to calibrate the thermal relationship, but its final volume was retained as input. The analysis therefore tests the transferability of the thermal relationship for growth anisotropy, not independent prediction of particle volume.

| T (°C) | L (TEM) (nm) | d (TEM) (nm) | ℓ inferred (nm) | ℓ fit (nm) | L fit (nm) | d fit (nm) | ℓ LOO (nm) | L LOO (nm) | d LOO (nm) |
| --- | --- | --- | --- | --- | --- | --- | --- | --- | --- |
| 21 | 79.0 | 19.7 | 5.755 | 5.921 | 80.29 | 19.54 | 5.971 | 80.67 | 19.50 |
| 22 | 73.9 | 18.9 | 5.450 | 5.612 | 75.11 | 18.75 | 5.635 | 75.29 | 18.72 |
| 22 (rep.) | 72.6 | 17.5 | 5.693 | 5.612 | 72.01 | 17.57 | 5.635 | 72.18 | 17.55 |
| 23 | 79.8 | 21.9 | 5.326 | 5.320 | 79.75 | 21.91 | 5.319 | 79.74 | 21.91 |
| 24 | 83.6 | 25.2 | 5.027 | 5.046 | 83.76 | 25.18 | 5.048 | 83.78 | 25.17 |
| 25 | 87.9 | 27.1 | 5.069 | 4.787 | 85.36 | 27.50 | 4.758 | 85.09 | 27.54 |
| 27 | 83.5 | 31.6 | 4.031 | 4.313 | 86.17 | 31.11 | 4.340 | 86.42 | 31.06 |
| 29 | 103.2 | 43.5 | 4.104 | 3.892 | 100.94 | 43.98 | 3.868 | 100.68 | 44.04 |
| 30 | 120.9 | 61.3 | 3.625 | 3.699 | 121.77 | 61.08 | 3.709 | 121.89 | 61.05 |
| 31 | 121.8 | 60.7 | 3.733 | 3.516 | 119.25 | 61.35 | 3.478 | 118.80 | 61.46 |
| 33 | 109.1 | 54.8 | 3.418 | 3.181 | 106.42 | 55.48 | 3.111 | 105.63 | 55.69 |
| 35 | 115.1 | 69.9 | 2.586 | 2.882 | 118.63 | 68.85 | 3.055 | 120.69 | 68.26 |

**Table S13.** Experimental TEM mean dimensions reported by Liu et al. inferred effective surface diffusion lengths, and results of full calibration (fit) and leave-one-temperature-out cross-validation (LOO). Both measurements at 22 °C were excluded together in the corresponding fold.

## S10. Comparative Evaluation of Alternative Growth Mechanisms

### S10.1. Geometric Comparison of Growth Mechanisms

Three mass-conserving cylindrical growth models were compared under identical initial dimensions and reference trajectories. Let $L$ and $d$ denote nanorod length and diameter, $\Omega$ the atomic volume, $J_l$ and $J_e$ the incident Au fluxes per unit area on the lateral and terminal surfaces, respectively, and $a = 2L/d$ the ratio of their areas. The dimensional growth velocities are $v_{\mathrm{L}} = \mathrm{d}L/\mathrm{d}t$ and $v_{\mathrm{d}} = \mathrm{d}d/\mathrm{d}t$, and $R = v_{\mathrm{L}}/v_{\mathrm{d}}$.

In the preferential tip deposition (PD) model, Au is deposited directly on both surfaces with a constant tip-to-lateral flux ratio $q = J_e/J_l \geq 1$, without interfacet adatom migration

$$v_L = 2\Omega J_l q, \qquad v_d = 2\Omega J_l, \qquad R = q$$

In the proposed migration model, based on lateral-to-tip migration (LTM), the incident flux per unit area is identical on both surfaces ($J_e = J_l = J$). A fraction $P$ of the Au adatoms deposited on the lateral surfaces reaches the nanorod tips before local crystalline incorporation. $P$ is the geometry-dependent migration probability defined in Section S2, and $\ell$ is the effective surface diffusion length

$$v_L = 2\Omega J(1 + aP), \qquad v_d = 2\Omega J(1 - P)$$

$$R = (1 + aP)/(1 - P)$$

In the preferential tip deposition model with tip-to-lateral migration (TLM), the terminal flux exceeds or equals the lateral flux, but a constant fraction b of the Au adatoms deposited at the tips is incorporated on the lateral surfaces. This formulation represents an effective branching model rather than a microscopic diffusion solution and does not account for simultaneous lateral-to-tip adatom migration. The growth rates are

$$v_L = 2\Omega J_l q(1 - b), \qquad v_d = 2\Omega J_l(1 + qb/a)$$

$$R = q(1 - b)/(1 + qb/a)$$

The total volumetric incorporation rate for PD and TLM is $\Omega(J_l A_l + J_e A_e)$, independent of $b$. TLM reduces to PD when $b = 0$. For $q = 1$, TLM gives $R \leq 1$ and cannot account for dominant elongation. For $q > 1$, tip-to-lateral migration can coexist with elongation and must be assessed quantitatively. The geometric comparison was performed by integrating $\mathrm{d}d/\mathrm{d}L = 1/R$ using the reference lengths as inputs. For Henkel et al.,[3] the reference trajectories were reconstructed from the published kinetic expressions using $L = 3 + 40.2[1 - \exp(-t/6)]$ and $d = 3 + 10.92[1 - \exp(-t/7.8)]$, with dimensions in nm and time in min. The curves were sampled at 251 equally spaced times between 5 and 30 min. These samples are not independent experimental observations. The experimental dimensions of Moreau et al.[6] (Table S3, 8-120 min) and the effective diameters of Vigderman and Zubarev,[8] (Tables S9 and S10, 3-12 h) were used over their full available intervals. The initial dimensions were imposed and excluded from the unweighted diameter RMSE. Integration used RK45 with relative and absolute tolerances of $10^{-10}$ and $10^{-11}$ and a maximum length step of 0.2 nm. Parameter optimization was performed using the bounded nonlinear least-squares algorithm implemented in the SciPy least_squares function. The parameter bounds were $1 \leq q \leq 1000$, $0 \leq b \leq 0.95$ and $0.01 \leq \ell \leq 100$ nm. The upper bound on q is numerical rather than a physical estimate.

| **Dataset** | **Model** | $q$ | $\ell$ **(nm)** | $b$ | **RMSE (nm)** |
| --- | --- | --- | --- | --- | --- |
| Henkel et al. | PD | 3.277 | — | — | 0.1911 |
| | LTM | — | 3.885 | — | 0.0762 |
| | TLM | 3.277 | — | $9.521 \times 10^{-14}$ | 0.1911 |
| Moreau et al. | PD | 6.468 | — | — | 1.3991 |
| | LTM | — | 5.806 | — | 0.7376 |
| | TLM | 6.468 | — | $1.956 \times 10^{-24}$ | 1.3991 |
| Vigderman and Zubarev | PD | 6.747 | — | — | 1.4139 |
| | LTM | — | 16.13 | — | 0.9780 |
| | TLM | 1000 | — | 0.6675 | 1.4059 |

**Table S14.** Optimized parameters and diameter RMSE for the three growth models. PD, LTM and TLM denote preferential tip deposition, lateral-to-tip migration and preferential tip deposition with tip-to-lateral migration, respectively.

The proposed LTM model reduces the diameter RMSE relative to PD by approximately 60%, 47% and 31% for Henkel et al.,[3] Moreau et al.,[6] and Vigderman and Zubarev,[8] respectively (Table S14 and Figures S5-S7). For Henkel et al. and Moreau et al., the optimized $b$ values are effectively zero, so TLM collapses to PD. For Vigderman and Zubarev, $b = 0.6675$ but $q$ reaches its upper bound of 1000, indicating poor parameter constraint. The improvement over PD is marginal and the error remains higher than for LTM despite the additional adjustable parameter.

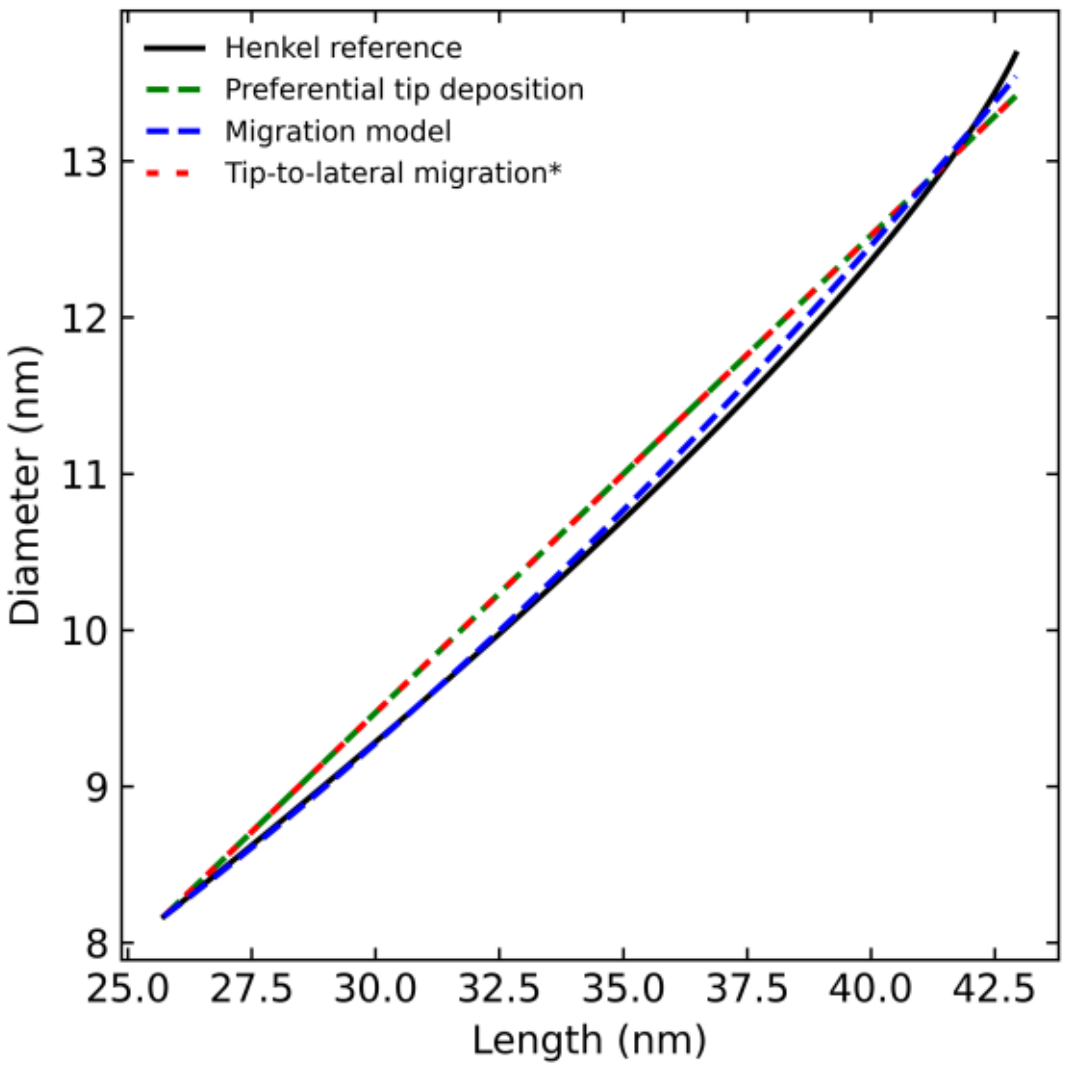

**Figure S5.** Diameter as a function of length for Henkel et al. and the three growth models. Identical initial dimensions and reference lengths were used. *Tip-to-lateral migration includes preferential deposition at the tips. The PD and TLM curves overlap.

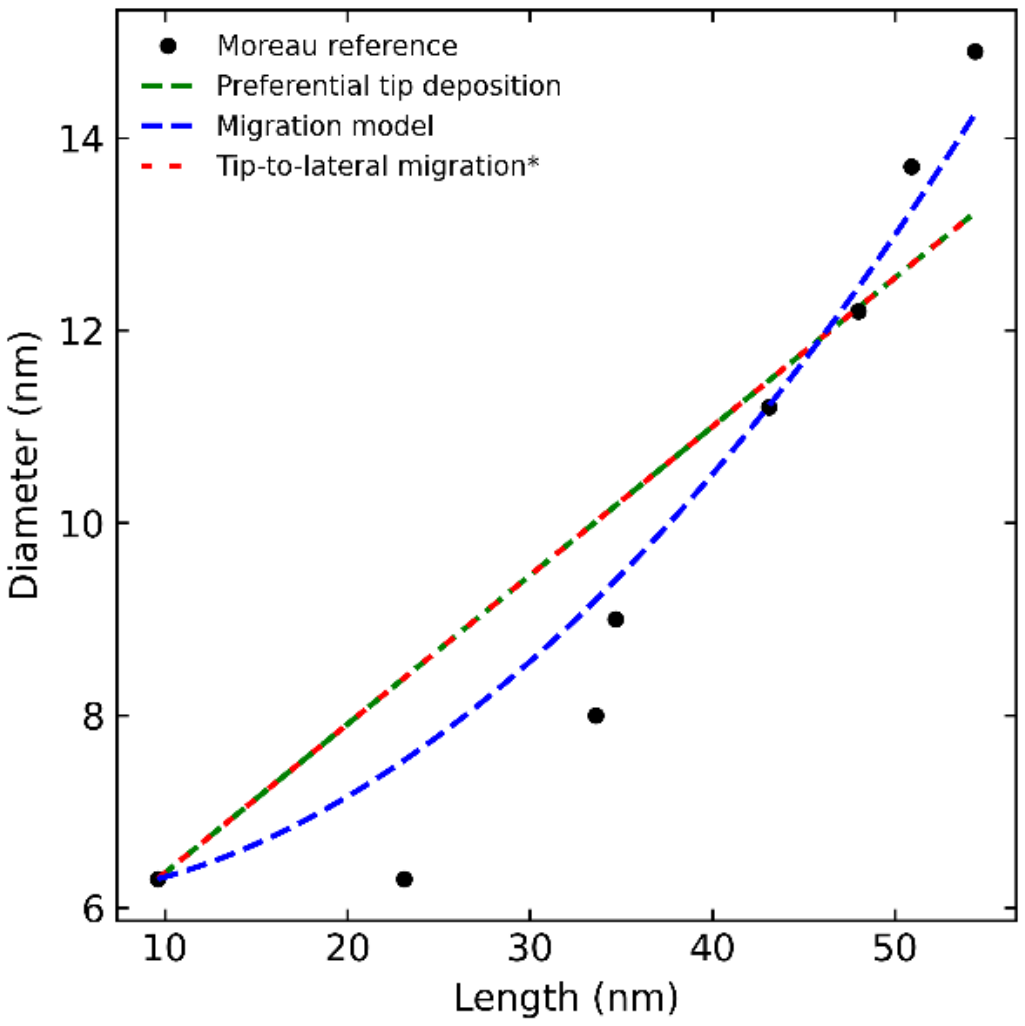

**Figure S6.** Diameter as a function of length for Moreau et al. and the three growth models. Identical initial dimensions and reference lengths were used. *Tip-to-lateral migration includes preferential deposition at the tips. The PD and TLM curves overlap.

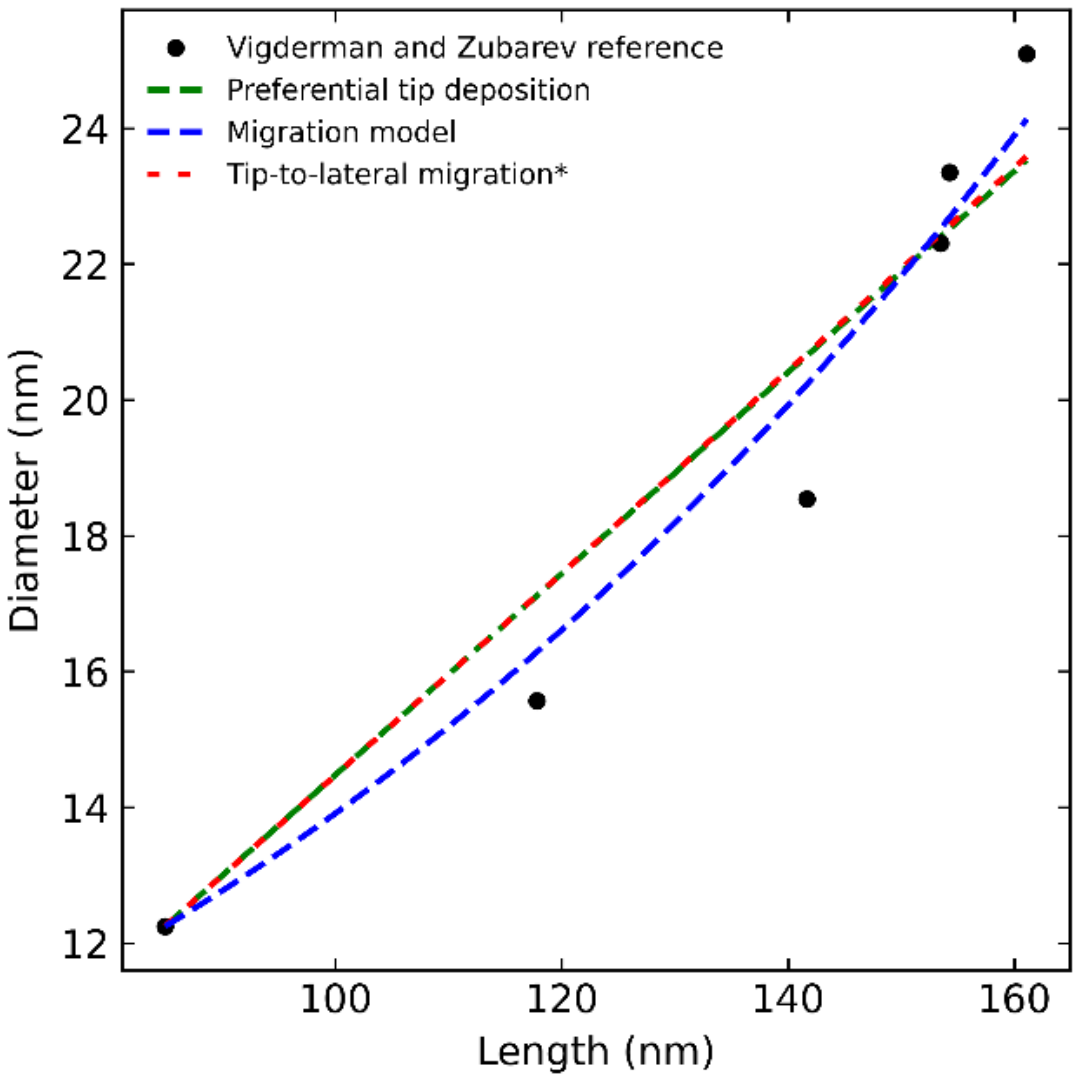

**Figure S7.** Diameter as a function of length for Vigderman and Zubarev and the three growth models. Identical initial dimensions and reference lengths were used. *Tip-to-lateral migration includes preferential deposition at the tips.

## S10.2. Temporal Evolution of Growth Anisotropy

To assess the ability of the three models to reproduce the evolution of growth anisotropy, the Henkel et al. reference dimensions were also fitted jointly in time using the normalized dimensional objective of Section S2. Each model uses the common exponential supply form $B \exp[-(t - 5)/T_j]$, with $B = 2\Omega J_l(5)$ for PD and TLM and $B = 2\Omega J(5)$ for LTM. $B$ and $T_j$ were optimized separately for each model together with $q$, $(q, b)$ or $\ell$, using the nonlinear least-squares procedure described in Section S2. Both $B$ and $T_j$ were constrained to positive values, while the bounds for $q$, $b$, and $\ell$ were identical to those specified in Section S10.1. All 251 reference samples were retained. Growth velocities were evaluated directly from the fitted differential equations rather than fitted independently. The optimized parameters ($B$ in nm/min, $T_j$ in min) were $B = 0.812245$, $T_j = 6.78636$ and $q = 3.27403$ for PD. TLM gave the same values with $b = 4.38783 \times 10^{-16}$. LTM gave $B = 1.03256$, $T_j = 7.04439$ and $\ell = 3.88658$ nm. The dimensional and kinetic errors obtained from the joint temporal fits are summarized in Table S15.

| Model | RMSE $L$ (nm) | RMSE $d$ (nm) | MAPE $v_{\mathrm{L}}$ (%) | MAPE $v_{\mathrm{d}}$ (%) | MAPE R (%) |
| --- | --- | --- | --- | --- | --- |
| PD | 0.297 | 0.100 | 19.09 | 14.51 | 42.86 |
| LTM | 0.119 | 0.033 | 12.46 | 6.68 | 21.80 |
| TLM | 0.297 | 0.100 | 19.09 | 14.51 | 42.86 |

**Table S15.** Dimensional RMSE and mean absolute percentage errors (MAPE) of the longitudinal and transverse growth rates and their ratio for the joint temporal fits.

The kinetic errors were quantified using the mean absolute percentage error (MAPE), calculated over all 251 equally spaced reference times between 5 and 30 min

$$\mathrm{MAPE}(X) = \frac{100}{N} \sum_{i=1}^{N} \left| \frac{X_i - X_{i,\mathrm{ref}}}{X_{i,\mathrm{ref}}} \right|$$

Here, $X$ denotes the longitudinal growth velocity, transverse growth velocity, or their ratio, and N = 251. The reference velocities were obtained by analytical differentiation of the reconstructed Henkel et al. dimensional trajectories, and the model velocities were evaluated directly from the fitted growth equations. For all three models, the AR ($A = L/d$) obeys the following relationship (Section S2)

$$\frac{\mathrm{d}A}{\mathrm{d}t} = \frac{v_d}{d}(R - A)$$

For PD, $R = q$ is constant, so $A$ approaches $q$ monotonically and cannot exhibit an interior maximum. For LTM, $R$ varies with the nanorod geometry through $P$ and the surface area ratio. An AR maximum can therefore emerge when $R$ crosses $A$ from above without imposing time-dependent deposition selectivity. For TLM, $R$ also depends on geometry when $b$ is nonzero. However, the optimized $b$ is effectively zero for the Henkel et al. temporal fit, and the resulting kinetic and AR trajectories are indistinguishable from those of PD (Figures S8 and S9).

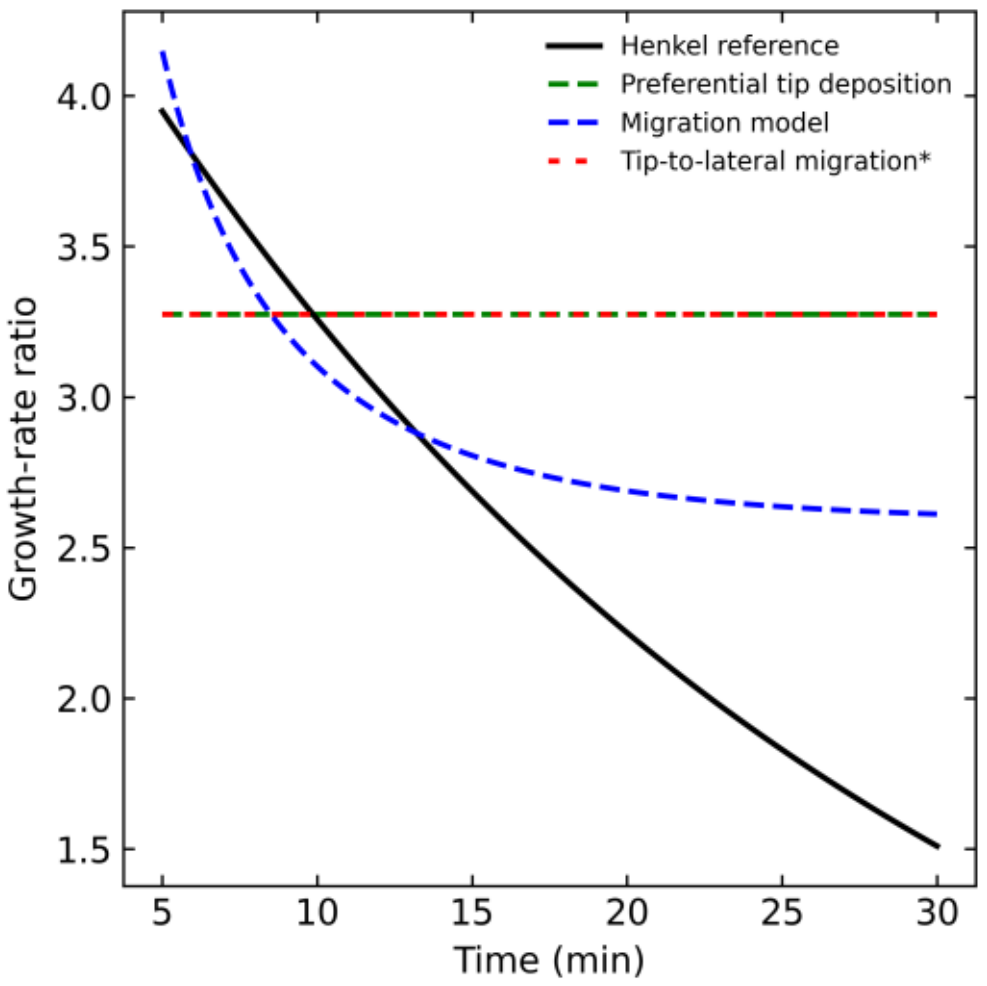

**Figure S8.** Longitudinal-to-transverse growth-rate ratio obtained from the joint temporal fits to the Henkel et al. reference trajectories. *Tip-to-lateral migration includes preferential deposition at the tips. The PD and TLM curves overlap.

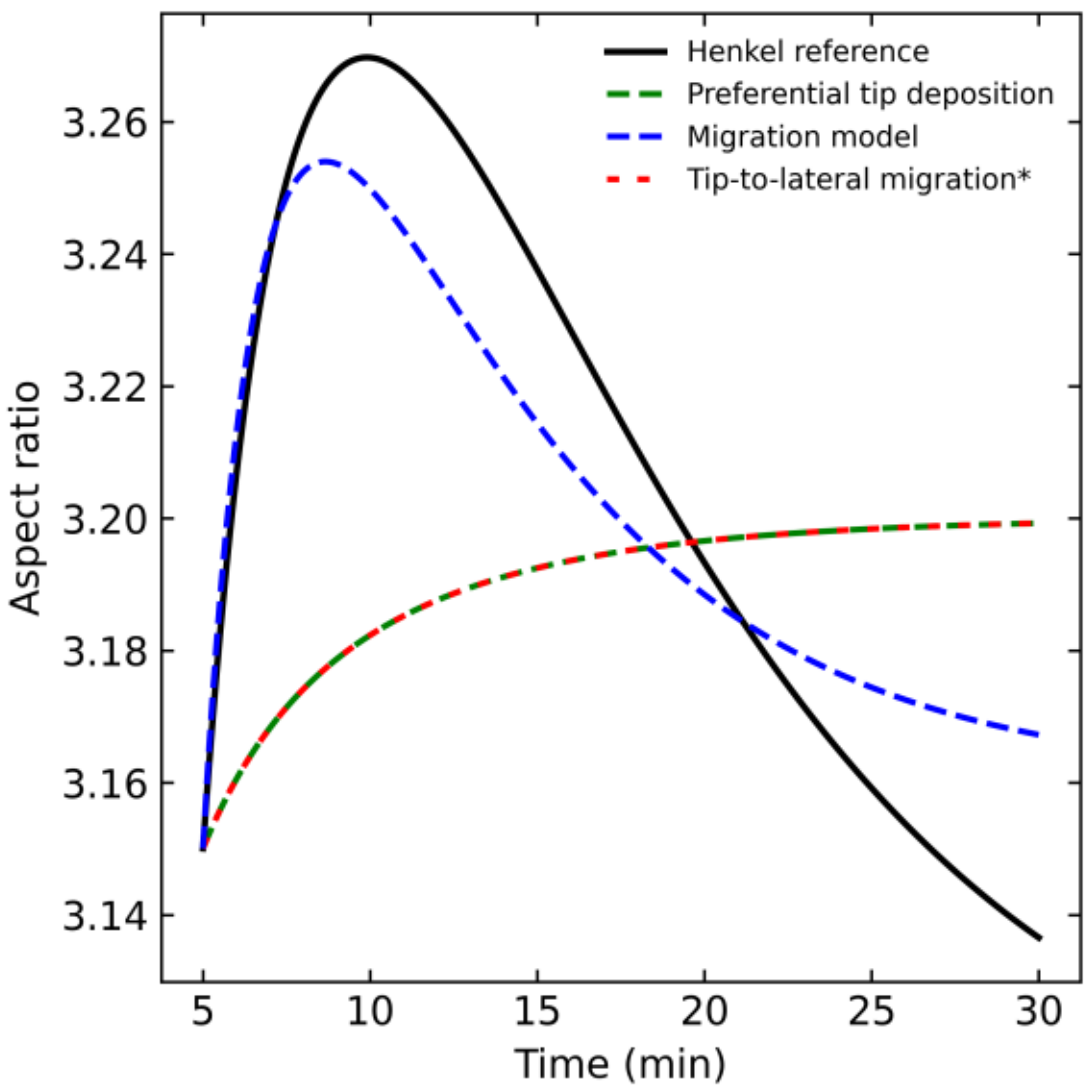

**Figure S9.** AR obtained from the joint temporal fits to the Henkel et al. reference trajectories. *Tip-to-lateral migration includes preferential deposition at the tips. The PD and TLM curves overlap.

The LTM model predicts an interior AR maximum at approximately 8.7 min, compared with 9.9 min for the reconstructed reference. Its growth-rate ratio decreases by 37.0% over the fitted interval, compared with 61.8% for the reference. Although the late decline is underestimated, the model captures the transition toward less anisotropic growth that is absent from the optimized PD and TLM trajectories.

## S10.3. Limiting Case of Exclusive Tip Deposition

The TLM model was further examined in the limiting case of exclusive terminal deposition, in which the incident lateral flux is zero. This is not a fourth independent mechanism but a limiting form of tip-to-lateral redistribution. For a cylindrical nanorod, the lateral and combined terminal areas are $\pi d_L$ and $\pi d^2/2$, respectively. The corresponding volume incorporation rates are $\pi d_L v_d/2$ and $\pi d^2 v_L/4$. Under exclusive terminal deposition, all incorporated Au originates from the terminal incident flux. With negligible desorption and accumulation, the cumulative fraction incorporated laterally over the interval $[t_0, t_1]$ is the ratio of lateral volume gain to total volume gain:

$$b = \frac{\Delta V_l}{\Delta V_l + \Delta V_e} = 1 - \frac{\Delta V_e}{\Delta V}.$$

The axial contribution to the instantaneous volume increase is

$$\frac{dV_e}{dt} = \frac{\pi d^2}{4} v_L.$$

Consequently,

$$\Delta V_e = \frac{\pi}{4} \int_{t_0}^{t_1} d\,(t)^2 v_L(t)\,dt.$$

The total volume increment follows from the cylindrical volume at the two endpoints:

$$\Delta V = \frac{\pi}{4} \left[d(t)^2 L(t)\right]_{t_0}^{t_1}.$$

Substitution and cancellation of the common geometric factor give

$$b = 1 - \frac{\int_{t_0}^{t_1} d\,(t)^2 v_L(t)\,dt}{\left[d(t)^2 L(t)\right]_{t_0}^{t_1}}, \qquad t_0 = 5\,\text{min}, \quad t_1 = 30\,\text{min}.$$

Evaluation of the integral from 5 to 30 min using the Henkel et al. reference trajectories yields $b = 0.686948$ (68.7%). This is a cumulative, volume-weighted fraction inferred from the reference dimensions, not an independently measured migration probability or a fitted branching parameter. It does not establish that the instantaneous branching fraction is constant. The following comparison tests the additional approximation of a constant branching fraction equal to this cumulative value. For the constant-branching test, the incident terminal supply is $J_e A_e$. The terminal and lateral volume balances are

$$\frac{A_e}{2} v_L = \Omega J_e A_e (1 - b), \qquad \frac{A_l}{2} v_d = \Omega J_e A_e b.$$

Using $A_e/A_l = d/(2L)$ and defining $B = 2\Omega J_e(t_0)$ gives

$$v_L = B \exp[-(t - t_0)/T_J](1 - b),$$

$$v_d = B \exp[-(t - t_0)/T_J]\frac{bd}{2L}.$$

For constant $0 \leq b < 1$ and positive supply, division eliminates the common time-dependent factor:

$$\frac{dd}{dL} = \frac{b}{2(1 - b)}\frac{d}{L}.$$

Separating variables and integrating from $(L_0, d_0)$ yields

$$\ln\frac{d}{d_0} = \frac{b}{2(1 - b)}\ln\frac{L}{L_0}.$$

Since $A = L/d$ and $A_0 = L_0/d_0$, the aspect ratio obeys

$$A = A_0\left(\frac{L}{L_0}\right)^{\frac{2-3b}{2(1-b)}}.$$

The exponent is constant; therefore, the aspect ratio increases for $b < 2/3$, decreases for $b > 2/3$, and remains constant for $b = 2/3$. An interior maximum cannot arise under these assumptions.

Here, B is the terminal supply scale and $T_j$ is its characteristic decay time. Both were fitted jointly to the reference dimensions using the normalized objective of Section S2, with identical initial geometry and all 251 reference samples. The optimized values were $B$ = 7.82157 nm $min^{-1}$ and $T$ = 6.78181 min. The LTM model retains the parameters of the joint temporal fit described above. Figure 8 of the main text compares the resulting AR trajectories.

## References

(1) He, X.; Cheng, F.; Chen, Z.-X. The Lattice Kinetic Monte Carlo Simulation of Atomic Diffusion and Structural Transition for Gold. *Sci. Rep.* **2016**, *6*, 33128. DOI: 10.1038/srep33128.

(2) Boisvert, G.; Lewis, L. J.; Puska, M. J.; Nieminen, R. M. Energetics of Diffusion on the (100) and (111) Surfaces of Ag, Au, and Ir from First Principles. *Phys. Rev. B* **1995**, *52*, 9078. DOI: 10.1103/PhysRevB.52.9078.

(3) Henkel, A.; Schubert, O.; Plech, A.; Sönnichsen, C. Growth Kinetic of a Rod-Shaped Metal Nanocrystal. *J. Phys. Chem. C* **2009**, *113*, 10390-10394. DOI: 10.1021/jp810979r.

(4) Rost, M. J.; Jacobse, L.; Koper, M. T. M. The Dualism between Adatom- and Vacancy-Based Single Crystal Growth Models. *Nat. Commun.* **2019**, 10, 5233. DOI: 10.1038/s41467-019-13188-0.

(5) Redner, S. *A Guide to First-Passage Processes*; Cambridge University Press: Cambridge, 2001. DOI: 10.1017/CBO9780511606014.

(6) Moreau, L. M.; Jones, M. R.; Roth, E. W.; Wu, J.; Kewalramani, S.; O’Brien, M. N.; Chen, B.-R.; Mirkin, C. A.; Bedzyk, M. J. The Role of Trace Ag in the Synthesis of Au Nanorods. *Nanoscale* **2019**, *11*, 11744-11754. DOI: 10.1039/C9NR03246K.

(7) Park, K.; Ouweleen, M.; Vaia, R. A. Product Metrics for the Manufacturability of Single-Crystal Gold Nanorods via Reaction Engineering. *ACS Appl. Mater. Interfaces* **2023**, *15*, 52827-52842. DOI: 10.1021/acsami.3c10094.

(8) Vigderman, L.; Zubarev, E. R. High-Yield Synthesis of Gold Nanorods with Longitudinal SPR Peak Greater than 1200 nm Using Hydroquinone as a Reducing Agent. *Chem. Mater.* **2013**, *25*, 1450-1457. DOI: 10.1021/cm303661d.

(9) González-Rubio, G.; Kumar, V.; Llombart, P.; Díaz-Núñez, P.; Bladt, E.; Altantzis, T.; Bals, S.; Peña-Rodríguez, O.; Noya, E. G.; MacDowell, L. G.; Guerrero-Martínez, A.; Liz-Marzán, L. M. Disconnecting Symmetry Breaking from Seeded Growth for the Reproducible Synthesis of High Quality Gold Nanorods. *ACS Nano* **2019**, *13*, 4424-4435. DOI: 10.1021/acsnano.8b09658.

(10) Liu, X.; Yao, J.; Luo, J.; Duan, X.; Yao, Y.; Liu, T. Effect of Growth Temperature on Tailoring the Size and Aspect Ratio of Gold Nanorods. *Langmuir* **2017**, *33*, 7479-7485. DOI: 10.1021/acs.langmuir.7b01635.

(11) Trembulowicz, A.; Ehrlich, G.; Antczak, G. Surface Diffusion of Gold on Quasihexagonal-Reconstructed Au(100). *Phys. Rev. B* **2011**, *84*, 245445. DOI: 10.1103/PhysRevB.84.245445.